\documentclass[journal=jctcce,manuscript=article,layout=traditional]{achemso}
\setkeys{acs}{articletitle=true,doi=true,keywords=true}

\usepackage[utf8]{inputenc}
\usepackage[T1]{fontenc}
\usepackage{lmodern}
\usepackage{microtype}

\usepackage{amsmath,amssymb,amsthm}
\usepackage{bm}
\usepackage{siunitx}
\usepackage{physics}
\AtBeginDocument{\RenewCommandCopy\qty\SI}

\usepackage{graphicx}
\graphicspath{{figures/}{figs/}{images/}}
\usepackage{tikz}
\usepackage{booktabs}
\usepackage{tabularx}
\usepackage{xstring}
\usepackage{etoolbox}

\usepackage[nameinlink,noabbrev]{cleveref}

\input{macros}

\newcommand*{\sbar}[1]{\overline{#1}}

\newcommand{\formatstate}[1]{%
  \IfStrEq{#1}{0}{%
    \def\statestr{0}%
  }{%
    \StrCount{#1}{,}[\sepcount]%
    \ifnum\sepcount=0
      \def\statestr{#1_i}%
    \else\ifnum\sepcount=1
      \StrBefore{#1}{,}[\qone]%
      \StrBehind{#1}{,}[\qtwo]%
      \def\statestr{\qone_i\qtwo_j}%
    \else\ifnum\sepcount=2
      \StrBefore{#1}{,}[\qone]%
      \StrBehind{#1}{,}[\temp]%
      \StrBefore{\temp}{,}[\qtwo]%
      \StrBehind{\temp}{,}[\qthree]%
      \def\statestr{\qone_i\qtwo_j\qthree_k}%
    \else
      \def\statestr{#1}%
    \fi\fi\fi
  }%
  \statestr
}

\title{A Unified Framework for Efficient Simulation of Linear and Nonlinear Vibronic Spectra}

\author{Andrea Bianchi}
\email{andrea.bianchi@sns.it}

\author{Julien Bloino}
\email{julien.bloino@sns.it}
\affiliation{Scuola Normale Superiore, Piazza dei Cavalieri 7, 56126 Pisa, Italy}

\begin{document}

\begin{abstract}
Computational spectroscopy generally relies on theoretical models and computational protocols developed for specific experimental techniques.
Extending simulations to new experimental setups may therefore require dedicated theoretical derivations and implementations, even when the underlying physical processes are similar.
Here, we present a unified time-dependent framework for the simulation of linear and nonlinear vibronic spectra within the harmonic approximation.
Optical responses, transition amplitudes, and multi-time correlations are described using a common representation of molecular operators and their time evolution. 
By separating the molecular contributions from the experimental conditions, different spectroscopies can be simulated without deriving and implementing dedicated response expressions. 
Nuclear contributions are evaluated analytically using Gaussian generating functions and moments, accounting for vibrational frequency changes, equilibrium displacements, Duschinsky mixing, and Herzberg--Teller effects without explicit summation over intermediate vibronic states. 
The framework is implemented in an open-source package, ARIES, where calculations are defined by providing electronic-structure data, specifying the sequence of light--matter interactions, the experimental conditions, and the desired spectroscopic quantity. 
The formulation is validated against independent numerical calculations and applied to rhodamine 6G, retaining all 186 vibrational modes and simulating one-photon absorption (OPA), resonance Raman (RR), coherent anti-Stokes Raman scattering (CARS), stimulated Raman scattering (SRS), and two-dimensional electronic spectroscopy (2DES) from the same molecular description. 
These results demonstrate how different spectroscopic experiments can be investigated within a single theoretical and computational framework.
\end{abstract}

\section{Introduction}
\label{sec:introduction}

Spectroscopy in general represents a powerful tool to probe the structural and physico-chemical properties of a molecule or complex ensembles.
Depending on the underlying process, the nature of excited electronic states can be probed directly, for instance through one-photon absorption (OPA) or fluorescence, or indirectly, like in resonance processes such as those occurring in spontaneous resonance Raman (RR) spectroscopy.~\cite{Petrenko2007}
The latter for instance provides  even state- and mode-selective information through inelastic scattering.
More complex techniques, involving several incident light sources in probe-pulse combinations, for example in coherent anti-Stokes Raman scattering (CARS)~\cite{Zumbusch1999}, stimulated Raman scattering (SRS)~\cite{Freudiger2008}, and two-dimensional electronic spectroscopy (2DES)~\cite{Jonas-2003_TwoDimensionalFemtosecondSpectroscopy}, extend the range of information that can be unveiled, through additional light–matter interactions, controlled pulse sequences, and multidimensional detection.
These techniques can involve different molecular states, characteristic timescales, and detection schemes, but their theoretical descriptions share a common structure based on light–matter interactions and molecular quantum propagation.~\cite{Mukamel1995}
Nevertheless, their simulations are generally formulated and implemented separately.
As experimental spectroscopists devise new setups to probe ever more complexes processes, the number of possible interaction pathways, temporal variables, and molecular correlation functions grow rapidly, making the derivation and implementation of each new spectroscopic response increasingly challenging.~\cite{RoseKrich2021Open}
Ideally, a practical computational framework should overcome this complexity without requiring a separate theoretical treatment for each experiment.

As a matter of fact, despite their practical differences, these spectroscopies share the same ingredients: molecular operators, quantum propagation between their insertions, and the coupling of the molecule to the radiation field.~\cite{Mukamel1995}
Their mathematical descriptions, however, involves different quantities.
State-resolved processes such as resonance Raman scattering are expressed through transition amplitudes between specified molecular states, while optical polarization and coherent nonlinear signals are described by Liouville-space response functions. 
Spectroscopic calculations can also involve $n$-time molecular correlation functions like full spectral RR calculations.~\cite{BIANCHI2026temperature} 
The formal relationship between these quantum representations is well established.~\cite{Mukamel1995} 
The harder computational question is how to exploit that relationship across different experimental observables without writing a separate implementation for each spectroscopy.

For processes involving different electronic states, the vibrationally-resolved electronic formalism, often shortened into vibronic, provides an accurate description of the overlap between states and thus transition probabilities.
Combined with the harmonic-oscillator approximation, it is rather straightforward to apply and sufficiently affordable to be applicable on medium-large molecular systems.
Compact equations that can be efficiently implemented into simulation codes can be developed within the second-quantization formalism, generally relying on simple relations such as the Duschinsky transformation\cite{Duschinsky-PURSS1937_transform} to connect the two sets of normal coordinates and derived bosonic operators, the latter accounting for structural changes and mode mixing connected to the transition.
Together with frequency changes, both effects matter as the two surfaces start differing appreciably.
Such a description, however, overlooks the role of the properties involve in the process.
Within the Franck--Condon (FC) approximation, their electronic transition moments act as a scaling factor, the modulation of the response being governed by the vibronic overlaps.
However, such a simple picture may fail to capture fully or even at all the actual response and the inclusion of non-Condon effects, starting from the Herzberg--Teller (HT) contributions\cite{Herzberg-ZPCB1933_HT_effect}, cannot be ignored, introducing a dependence of the property on the nuclear coordinates.

A core advantage of time-dependent formulations is that they avoid explicit sums over intermediate vibrational eigenstates, whose number grows rapidly in conventional sum-over-states approaches.
Truncating these sums is necessary for computational feasibility, but assessing their convergence is problematic.
Within the harmonic approximation, nuclear propagators remain Gaussian even when the electronic states have different normal modes, allowing their analytical evaluation.
Time-dependent formulations of vibronic spectroscopy have now exploited these advantages for several decades.~\cite{Lee1979} 
Petrenko and Neese, Santoro and co-workers, and Baiardi, Bloino, and Barone gave general treatments including FC, HT, and Duschinsky effects, first for linear spectra and later for RR scattering. \cite{Tannor1982,Petrenko-2017_NewEfficientMethod,Santoro-JCP2007_FCclasses_FC,Baiardi2013,Baiardi2014RR} 
These developments have been incorporated into widely used electronic-structure packages, such as \textsc{Gaussian} or ORCA, as well as dedicated programs like \textsc{FCclasses3} for instance.\cite{Gaussian16,ORCA2020,CerezoSantoro2023} 
As a result, detailed vibronic spectra can now be simulated efficiently for a broad range of molecular systems.

The same harmonic and Gaussian-based machinery has been also ported to coherent nonlinear spectroscopy.
Gaussian-wavepacket methods and squeezed-state representations have been used to evaluate multidimensional response functions with frequency shifts and Duschinsky mixing included.\cite{Begusic2020Third,Begusic2021FiniteT,Quintela2023} 
For instance, FC2DES treats third-order two-dimensional electronic spectra directly in the harmonic picture and has since been extended to HT contributions.\cite{Allan2025FC2DES,Allan2025FC2DESHT} 
Analytical treatments have advanced further: Troiani derived arbitrary-order non-Condon response functions in displaced-oscillator models, and Philipp and Begu\v{s}i\'c obtained high-order FC multi-time correlations for general harmonic surfaces, including Duschinsky coupling and finite-temperature effects.\cite{Troiani2026HT,PhilippBegusic2026}

A complementary direction has focused on general numerical frameworks for nonlinear spectroscopy. 
The Ultrafast Spectroscopy Suite (UFSS), for instance, generates Liouville pathways automatically and simulates nonlinear signals efficiently for arbitrary pulse sequences, including overlapping pulses and open-system dynamics.\cite{RoseKrich2019UF2,RoseKrich2021Open,RoseKrich2021Diagrams} 
These methods are not tied to harmonic molecular models and can treat a wide range of dynamical processes. 
But that generality has a price. 
The computational cost depends on the molecular representation in use and can grow steeply once the vibrational space is large.

The two directions are complementary. 
Analytical harmonic methods make complex molecular dynamics computationally tractable, while general response approaches extend the systematic description to a wider range of spectroscopic processes.
Combining the two would move beyond spectroscopy-specific formulations without giving up the computational advantages of harmonic propagation.
The same framework should then accommodate transition amplitudes, nonlinear response functions, and arbitrary chronological $n$-time correlations.
No separate molecular expression would be needed for each technique.

Here, we develop a unified time-dependent formulation of vibronic processes within the harmonic approximation.
Projected transition amplitudes, Liouville-space responses, and chronological $n$-time correlations all follow from one representation of the molecular operators and their time evolution. 
A given experiment is then specified by its interaction sequence, boundary conditions, and observations. 
Linear and nonlinear processes alike are handled by the same machinery.

A central aspect of the formulation is the separation of molecular dynamics from experimental timing. 
For each chronological pathway a molecular kernel describes the propagation between successive interactions and observations, while a scalar temporal weight accounts for the applied fields, experimental delays, and the selected time- or frequency-domain acquisition.
With this separation, temporal integrations and Fourier transforms simplify independently of the molecular calculation. 
Continuous-wave, impulsive, and finite-pulse excitation follow from the same treatment, with no spectroscopy-specific temporal expressions.

The efficient evaluation of the molecular kernels relies on the Gaussian structure of harmonic propagation. 
Coordinate-dependent transition properties and arbitrary vibrational excitations introduce polynomial factors, which we handle with Gaussian generating functions and moments.
This generalizes our earlier treatment of arbitrary vibrational transitions in RR and resonance Raman optical activity (RROA) to more general molecular operator sequences.\cite{Bianchi2026arbitrary} 
The method accounts for frequency changes, equilibrium displacements, Duschinsky rotation, and HT effects.
It also applies to suitable harmonic descriptions in internal coordinates.

An important practical advantage is that the framework can be used directly with relatively cheap molecular data from standard electronic-structure calculations. 
Equilibrium geometries, vibrational frequencies, normal modes, and transition properties are taken from quantum-chemistry calculations and combined with the desired experimental configuration of interest. 
This provides a straightforward route to simulating different spectroscopies from the same molecular description. 

We validate the formulation against independent theoretical and computational approaches.
Nonlinear spectra are compared with UFSS, while projected transition amplitudes are checked against independent reference calculations.
Intermediate-state completeness relations tie projected amplitudes to higher-order correlations, giving an additional test of the multi-time molecular kernels.

To assess the applicability of the framework to molecular systems, we adopt rhodamine 6G (R6G), a molecule of 64 atoms and 186 vibrational modes, as a common test system and simulate OPA, RR, CARS, SRS, and 2DES. 
These five spectroscopies span projected and Liouville-space observables, linear and nonlinear, all from a single harmonic description of the molecule. 
In this paper, we investigate whether the same molecular and temporal machinery can be applied to such different experimental signals without technique-specific response implementations.

\section{Theory}
\label{sec:theory}
We treat the applied fields as a perturbation to the field-free molecular Hamiltonian and evaluate the response at the selected perturbative order.
Atomic units are used unless stated otherwise. 

\subsection{Liouville evolution and molecular pathways}
\label{sec:pathways}
\label{sec:liouville}
\label{sec:general_observables}

The molecular density operator obeys the Liouville--von Neumann equation,
\begin{equation}
  \frac{\mathrm d\hat\rho(t)}{\mathrm dt}
  =-\mathrm i[\hat H(t),\hat\rho(t)],
  \qquad
  \hat H(t)=\hat H_0+\hat V(t),\qquad \hat V(t)=-\sum_{\alpha}f_\alpha(t;\theta_\alpha)\hat P_\alpha.
  \label{eq:interactingH}
\end{equation}
Here $\hat H_0$ is the field-free Hamiltonian, $\hat P_\alpha$ is the molecular operator coupled to field $\alpha$, and $f_\alpha(t;\theta_\alpha)$ describes its time dependence.
The parameter $\theta_\alpha$ is the field's experimental time reference, such as its pulse center. For electric-dipole excitation, $\hat P_\alpha$ is the selected component of $\hat{\boldsymbol\mu}$, so the perturbation reduces to $-\hat{\boldsymbol\mu}\cdot\mathbf E(t)$.

For an initial stationary density $\hat\rho_0$, with $[\hat H_0,\hat\rho_0]=0$, we introduce the field-free propagator and interaction superoperator
\begin{equation}
  \mathcal G(\tau)[X]
    =e^{-\mathrm i\hat H_0\tau}X e^{+\mathrm i\hat H_0\tau},
  \qquad
  \mathcal V_\alpha[X]=\mathrm i[\hat P_\alpha,X].
  \label{eq:superoperators}
\end{equation}

The full propagator $\mathcal U(b,a)$, with $\hat\rho(b)=\mathcal U(b,a)[\hat\rho(a)]$, satisfies
\begin{equation}
  \mathcal U(b,a)=\mathcal G(b-a)
  +\sum_{\alpha}\int_a^b\mathrm du\,
     f_\alpha(u;\theta_\alpha)\mathcal G(b-u)\mathcal V_\alpha\mathcal U(u,a).
  \label{eq:dyson_equation}
\end{equation}

Let us assume that we have $N^{\mathrm o}$ molecular observable operators $\hat O_\alpha^{\mathrm{obs}}$ at ordered times $t_1^{\mathrm o}<\cdots<t_{N^{\mathrm o}}^{\mathrm o}$.
After introducing the vector $\boldsymbol\theta$, which collects the field time references, we can write the chronological correlation is
\begin{equation}
    C(\boldsymbol t^{\mathrm o},\boldsymbol\theta)=\operatorname{Tr}\Big\{
       \hat O_{N^{\mathrm o}}^{\mathrm{obs}}
        \mathcal U(t_{N^{\mathrm o}}^{\mathrm o},t_{N^{\mathrm o}-1}^{\mathrm o})\Big[
        \cdots \hat O_2^{\mathrm{obs}}\mathcal U(t_2^{\mathrm o},t_1^{\mathrm o})\big[
        \hat O_1^{\mathrm{obs}}\mathcal U(t_1^{\mathrm o},0)[\hat\rho_0]
        \big]\cdots\Big]
    \Big\}.
  \label{eq:chronological_correlations}
\end{equation}

For example, if we consider a single contribution to C, with two field interactions and two observations ordered in the sequence $0<t_1^{\mathrm f}<t_1^{\mathrm o}<t_2^{\mathrm f}<t_2^{\mathrm o}$, then Equation~\eqref{eq:chronological_correlations} with only this contribution in the Dyson expansion retained becomes,
\begin{equation}
  \begin{aligned}
    C(t_1^{\mathrm o},t_2^{\mathrm o},\boldsymbol\theta)
    ={}&\int_0^{t_1^{\mathrm o}}\!\mathrm dt_1^{\mathrm f}
       \int_{t_1^{\mathrm o}}^{t_2^{\mathrm o}}\!\mathrm dt_2^{\mathrm f}\,
       f_1(t_1^{\mathrm f};\theta_1)
       f_2(t_2^{\mathrm f};\theta_2)\\
    &\times\operatorname{Tr}\!\Big\{
       \hat O_2^{\mathrm{obs}}\mathcal G(t_2^{\mathrm o}-t_2^{\mathrm f})\Big[
       \mathcal V_2\mathcal G(t_2^{\mathrm f}-t_1^{\mathrm o})\Big[ \hat O_1^{\mathrm{obs}}
       \mathcal G(t_1^{\mathrm o}-t_1^{\mathrm f})\big[
       \mathcal V_1[\hat\rho_0]\big]\Big]\Big]\Big\}.
  \end{aligned}
  \label{eq:two_observation_expansion}
\end{equation}
The same construction can be applied to any selected sequence of interactions and observations.
For an ordered event sequence, we collect the times into a list $\bvec{s}$ whose elements are ordered so that $s_1<\cdots<s_n$.
At a field interaction, we have $s_j=t_\alpha^{\mathrm f}$ and $\mathcal A_j=\mathcal V_\alpha$, while, at an observation, $s_j=t_\beta^{\mathrm o}$ and $\mathcal A_j[X]=\hat O_\beta^{\mathrm{obs}}X$.
We can thus recast Equation~\eqref{eq:chronological_correlations} into
\begin{equation}
  \begin{aligned}
    C(\boldsymbol t^{\mathrm o},\boldsymbol\theta)
    ={}&\int_{0\leq s_1<\cdots<s_n}
       \!\mathrm d\boldsymbol t^{\mathrm f}\,
       \left[\prod_\alpha
       f_\alpha(t_\alpha^{\mathrm f};\theta_\alpha)\right]\\
    &\times\operatorname{Tr}\!\left[
       \mathcal A_n\mathcal G(s_n-s_{n-1})
       \cdots\mathcal A_2\mathcal G(s_2-s_1)
       \mathcal A_1[\hat\rho_0]
    \right].
  \end{aligned}
  \label{eq:ordered_interactions}
\end{equation}

For the stationary initial density, the molecular trace depends on the intervals between events.
To separate this propagation from the absolute timing of the pulses and observations, we introduce the first-event time $s=s_1$ and the intervals
\begin{equation}
  \tau_j=s_{j+1}-s_j\geq0,\qquad
  s_j=s+\sum_{q}^{j-1}\tau_q.
  \label{eq:event_intervals}
\end{equation}

Resolving each interaction commutator into left and right actions gives the ket and bra pathways $p$.
Each pathway also specifies the chronological positions of the observations relative to the field interactions.
Collecting the scalar factors $+\mathrm i$ and $-\mathrm i$ from the commutator in~\eqref{eq:superoperators} into $c_p$, and summing the contributions compatible with the chosen perturbative order and field signature gives
\begin{equation}
  \begin{aligned}
    C(\boldsymbol t^{\mathrm o},\boldsymbol\theta)
      ={}&\sum_{p\in\mathcal P}c_p
        \int_{0\leq s_1<\cdots<s_n}
        \!\mathrm d\boldsymbol t^{\mathrm f}\,
        \left[\prod_{j\in I_p}f_{p,j}(s_j)\right]
        K_p(\boldsymbol\tau),\\[1ex]
    K_p(\boldsymbol\tau)
      ={}&\operatorname{Tr}\!\left[
        \mathcal A_{p,n}\mathcal G(\tau_{n-1})
        \mathcal A_{p,n-1}\cdots
        \mathcal G(\tau_1)\mathcal A_{p,1}[B_p]
      \right].
  \end{aligned}
  \label{eq:pathway_kernel}
\end{equation}
Here $B_p=\hat\rho_0$ for density correlations. At an interaction, $\mathcal A_{p,j}$ is the selected left or right multiplication by the coupling operator; at an observation, it is left multiplication by the observable operator.
The set $I_p$ contains the field-interaction positions, and $f_{p,j}$ is the field factor assigned to event $j$.

\paragraph{Projected amplitudes and correlations.}
\label{sec:theory_pathways}

For spectroscopies such as resonance Raman, projected amplitudes provide an alternative construction of the correlation function. 
Let $\hat X(\boldsymbol s)$ denote the ordered molecular operator product at event times $\boldsymbol s$, which may contain multiple time variables. 
For an initial state density $\hat\rho_0=\sum_{\mathbb I}p_{\mathbb I}|\Psi_{\mathbb I}\rangle\langle\Psi_{\mathbb I}|$, insertion of the resolution of the identity \(I = \sum_{\mathbb I'} |\Psi_{\mathbb I'}\rangle\langle\Psi_{\mathbb I'}|\) gives~\cite{Lee1992}
\begin{equation}
\begin{aligned}
 \operatorname{Tr}[\hat X^\dagger(\boldsymbol s)\hat X(\boldsymbol s')\hat\rho_0]
 &=\sum_{\mathbb I,\mathbb I'}p_{\mathbb I}
 a_{\mathbb I'\mathbb I}(\boldsymbol s)^*
 a_{\mathbb I'\mathbb I}(\boldsymbol s'),\\
 a_{\mathbb I'\mathbb I}(\boldsymbol s)
 &=\langle\Psi_{\mathbb I'}|\hat X(\boldsymbol s)|\Psi_{\mathbb I}\rangle.
\end{aligned}
\label{eq:amplitude_correlation}
\end{equation}
This relation also applies to multi-time correlations of this form, since $\hat X(\boldsymbol s)$ can contain an arbitrary number of molecular operator insertions.
The kernel in Equation~\eqref{eq:pathway_kernel} can also represents projected amplitudes with $B_p=|\Psi_{\mathbb I}\rangle\langle\Psi_{\mathbb I'}|$ and the appropriate selected operator actions.
This boundary acquires the free phase $e^{\mathrm i(E_{\mathbb I'}-E_{\mathbb I})s}$. 

\subsection{Experimental times and signal acquisition}
\label{sec:times}

The times defined by the experimental setup are the observation times $\boldsymbol t^{\mathrm o}$ and the pulse time references $\boldsymbol\theta$. 
The complex response $F$ is obtained by fixing or scanning these times, or their differences, or by taking their Fourier transform. 
We collect the retained time coordinates and Fourier frequencies in $\mathbf y$.

A scalar weight $\chi(\boldsymbol t^{\mathrm o},\boldsymbol\theta;\mathbf y)$ specifies the operations on both observation and pulse times.
Fixing a time or delay $x$ contributes $\delta(x-t^{\mathrm{fix}})$, while its Fourier transform contributes to $e^{\pm\mathrm i\omega x}$.
Scanning simply varies a retained value. Thus
\begin{equation}
    F(\mathbf y)={}
      \int\!\mathrm d\boldsymbol\theta\,
      \int_{0\leq t_1^{\mathrm o}<\cdots<t_{N^{\mathrm o}}^{\mathrm o}<\infty}
        \!\mathrm d\boldsymbol t^{\mathrm o}\chi(\boldsymbol t^{\mathrm o},\boldsymbol\theta;\mathbf y)
        C(\boldsymbol t^{\mathrm o},\boldsymbol\theta).
  \label{eq:correlation_to_acquired_response}
\end{equation}

For pathway $p$, we insert the kernel expansion of $C$
\begin{equation}
    W_p(\boldsymbol\tau;\mathbf y)
      =\int \!\mathrm d\boldsymbol\theta\,
          \int_0^\infty\!\mathrm ds\,e^{\mathrm i\Delta_p s}\prod_{j\in I_p}
        f_{p,j}\!\left(s+\sum_{q<j}\tau_q;\theta_{p,j}\right)\chi(\boldsymbol t_p^{\mathrm o},\boldsymbol\theta;\mathbf y),
  \label{eq:temporal_weight}
\end{equation}
where $\Delta_p=0$ for stationary density correlations, and $\Delta_p=E_{\mathbb I'}-E_{\mathbb I}$ for projected amplitudes. The response becomes
\begin{equation}
    F(\mathbf y)=\sum_{p\in\mathcal P}c_p
      \int_{\boldsymbol\tau\geq0}\!\mathrm d\boldsymbol\tau\,
        K_p(\boldsymbol\tau)W_p(\boldsymbol\tau;\mathbf y).
  \label{eq:kernel_weight_decomposition}
\end{equation}

Thus $K_p$ describes the molecular propagation, while $W_p$ contains the pulses and the chosen time or frequency representation.
For a given spectroscopic quantity $X$, the complex response $F$ is combined with the required optical factors and polarization contractions:
\begin{equation}
  S^{(X)}(\mathbf y)=\mathcal A^{(X)}[F](\mathbf y).
  \label{eq:signal_acquisition}
\end{equation}
Here $\mathcal A^{(X)}$ specifies the Cartesian contractions and optical conversion appropriate to the chosen spectroscopic quantity; it is not an additional molecular operator insertion.
For a polarization response, it may retain the polarization, convert it to the emitted field $E_{\mathrm s}$, or form an intensity $|E_{\mathrm s}|^2$ or a heterodyne contribution $2\operatorname{Re}(E_{\mathrm{ref}}^*E_{\mathrm s})$ with reference field $E_{\mathrm{ref}}$.

\subsection{Harmonic coordinate representation}
\label{sec:harmonic}

Within the adiabatic approximation, the field-free Hamiltonian is block-diagonal in the electronic states,
\begin{equation}
 \hat H_0=\sum_M|\Phi_M\rangle\langle\Phi_M|\otimes\hat H_M,
 \qquad
 \hat H_M=E_M-\frac12\nabla_{\mathbf Q_M}^{2}
 +\frac12\mathbf Q_M^T\boldsymbol\Omega_M^2\mathbf Q_M.
 \label{eq:harmonic_H}
\end{equation}
Here $M$ labels the electronic states, $|\Phi_M\rangle$ denotes the corresponding electronic wavefunction, and $\hat H_M$ is the nuclear Hamiltonian associated with state $M$.
Within the harmonic approximation $E_M$ is the energy at the minimum of the corresponding potential energy surface and $\boldsymbol\Omega_M$ contains its positive mode frequencies. 
For a density block $\hat X_{MM'}$,
\begin{equation}
 (\mathcal G(\tau)[\hat X])_{MM'}
 =e^{-\mathrm i\hat H_M\tau}\hat X_{MM'}e^{+\mathrm i\hat H_{M'}\tau}.
 \label{eq:electronic_block_propagation}
\end{equation}
The ket evolves on $M$ and the bra undergoes adjoint propagation on $M'$.

All electronic surfaces are expressed in a common reference coordinate frame $\mathbf s^{\text{ref}}$, constructed using either Cartesian or internal coordinates.
The common reference normal coordinates $\overline{\mathbf{Q}}$ are defined by
\begin{equation}
	\mathbf s^{\text{ref}}=\mathbf s^{\text{ref}}_0+\mathbf L^{\text{ref}}\overline{\mathbf{Q}},
 \label{eq:common_reference_coordinates}
\end{equation}
Here $\mathbf s^{\text{ref}}_0$ is the reference origin, and $\mathbf L^{\text{ref}}$ contains the reference normal-mode displacement vectors in the chosen coordinates.
The reference modes may, for example, be those of the ground-state Hessian.
The Duschinsky transformation relates $\overline{\mathbf{Q}}$ to the normal coordinates of surface $M$,
\begin{equation}
 \mathbf Q_M=\mathbf J_M \overline{\mathbf{Q}} -\mathbf K_M,
 \qquad
 \overline{\mathbf{Q}} =\mathbf J_M^{-1}(\mathbf Q_M+\mathbf K_M).
 \label{eq:duschinsky}
\end{equation}
For a non-orthogonal transformation, the unitary change in the wavefunction is
\begin{equation}
 \widetilde\psi_M(\overline{\mathbf{Q}})
 =|\det\mathbf J_M|^{1/2}
 \psi_M\!\left(\mathbf J_M\overline{\mathbf{Q}}-\mathbf K_M\right).
 \label{eq:coordinate_wavefunction_measure}
\end{equation}

The corresponding propagator kernel is
\begin{equation}
 \widetilde U_M(\overline{\mathbf{Q}}',\overline{\mathbf{Q}};\tau)
 =|\det\mathbf J_M| U_M\!\left(\mathbf J_M\overline{\mathbf{Q}}'-\mathbf K_M,
              \mathbf J_M\overline{\mathbf{Q}}-\mathbf K_M;\tau\right).
\label{eq:coordinate_propagator_measure}
\end{equation}

Within the harmonic approximation, the nuclear propagator is given by the Mehler kernel, in the normal coordinates of electronic state $M$, its coordinate representation is
\begin{equation}
  \begin{aligned}
  U_M(\mathbf Q'_M,\mathbf Q_M;\tau)
  ={}&N_M^{(0)}(\tau)\exp\!\Big[
  \mathrm i\Big(
  \frac12\mathbf Q_M'^{T}\mathbf C_M\mathbf Q'_M\\
  &+\frac12\mathbf Q_M^{T}\mathbf C_M\mathbf Q_M
  -\mathbf Q_M'^{T}\mathbf S_M\mathbf Q_M
  \Big)\Big],
  \end{aligned}
\end{equation}
where
\begin{equation}
  \mathbf C_M=\boldsymbol\Omega_M
  \cot(\boldsymbol\Omega_M\tau),
  \qquad
  \mathbf S_M=\boldsymbol\Omega_M
  \csc(\boldsymbol\Omega_M\tau).
\end{equation}
The normalization $N_M^{(0)}(\tau)$ includes the harmonic propagator prefactor and the electronic phase $e^{-\mathrm i E_M\tau}$.

Substituting the Duschinsky transformation $\mathbf Q_M=\mathbf J_M\overline{\mathbf Q} -\mathbf K_M$ into both endpoints preserves the Gaussian form. 
The quadratic coefficients are transformed by $\mathbf J_M$, while the displacement $\mathbf K_M$ introduces additional linear and constant terms.
The resulting propagator in the common reference coordinates is

\begin{equation}
\begin{aligned}
 \widetilde U_M(\overline{\mathbf{Q}}',\overline{\mathbf{Q}};\tau)
 ={}&\mathcal N_M(\tau)\exp\!\Bigg\{\mathrm i\Bigg[
 \frac12\overline{\mathbf{Q}}'^T\widetilde{\mathbf C}_M\overline{\mathbf{Q}}'
 +\frac12\overline{\mathbf{Q}}^T\widetilde{\mathbf C}_M\overline{\mathbf{Q}}
 -\overline{\mathbf{Q}}'^T\widetilde{\mathbf S}_M\overline{\mathbf{Q}} +(\mathbf b_M^{\mathrm{prop}})^T(\overline{\mathbf{Q}}'+\overline{\mathbf{Q}})
 +\eta_M\Bigg]\Bigg\}\\
 ={}&\mathcal N_M(\tau)\exp\!\left[
 \phi_M(\overline{\mathbf{Q}}',\overline{\mathbf{Q}};\tau)\right].
\end{aligned}
\label{eq:transformed_propagator}
\end{equation}
Here we define $\phi_M$ as the full scalar exponent, including its quadratic, linear, and constant terms.
The transformed matrices are
\begin{equation}
\begin{aligned}
 \widetilde{\mathbf C}_M&=\mathbf J_M^T\mathbf C_M\mathbf J_M,
 &\widetilde{\mathbf S}_M&=\mathbf J_M^T\mathbf S_M\mathbf J_M,\\
 \mathbf b_M^{\mathrm{prop}}&=\mathbf J_M^T(\mathbf S_M-\mathbf C_M)\mathbf K_M,
 &\eta_M&=\mathbf K_M^T(\mathbf C_M-\mathbf S_M)\mathbf K_M.
\end{aligned}
\label{eq:transformed_coefficients}
\end{equation}
The scalar normalization is
\begin{equation}
 \mathcal N_M(\tau)=|\det\mathbf J_M|e^{-\mathrm iE_M\tau}
 \det\!\left[\frac{\boldsymbol\Omega_M}
 {2\pi\mathrm i\sin(\boldsymbol\Omega_M\tau)}\right]^{1/2}.
\end{equation}
The phase convention for this square root and the assembled Gaussian determinant is specified below. 

Coordinate matrix elements of the block propagator give
\begin{equation}
\begin{aligned}
 (\mathcal G(\tau)[\hat X])_{MM'}(\overline{\mathbf{Q}}^{\mathrm L\prime},\overline{\mathbf{Q}}^{\mathrm R\prime})
 =\int\mathrm d\overline{\mathbf{Q}}^{\mathrm L}\,\mathrm d\overline{\mathbf{Q}}^{\mathrm R}\;&
 \widetilde U_M(\overline{\mathbf{Q}}^{\mathrm L\prime},\overline{\mathbf{Q}}^{\mathrm L};\tau)
 \hat X_{MM'}(\overline{\mathbf{Q}}^{\mathrm L},\overline{\mathbf{Q}}^{\mathrm R})\\
 &\times\widetilde U_{M'}(\overline{\mathbf{Q}}^{\mathrm R\prime},\overline{\mathbf{Q}}^{\mathrm R};\tau)^*.
\end{aligned}
\label{eq:coordinate_block_propagation}
\end{equation}
Superscripts $\mathrm L$ and $\mathrm R$ identify ket and bra coordinates in the same reference frame. 

For $n$ events, let $\overline{\mathbf{Q}}_j^{\mathrm L}$ and $\overline{\mathbf{Q}}_j^{\mathrm R}$ be the two branch coordinates at event $j$, and $P_{p,j}$ the selected electronic operator matrix element. Repeated propagation and the final trace give
\begin{equation}
\begin{aligned}
 K_p(\boldsymbol\tau)=\int&\left[\prod_{j}^{n}\mathrm d\overline{\mathbf{Q}}_j^{\mathrm L}\right]
 \left[\prod_{j}^{n-1}\mathrm d\overline{\mathbf{Q}}_j^{\mathrm R}\right]
 B_p(\overline{\mathbf{Q}}_1^{\mathrm L},\overline{\mathbf{Q}}_1^{\mathrm R})
 \prod_{j}^{n}P_{p,j}(\overline{\mathbf{Q}}_j^{\mathrm L},\overline{\mathbf{Q}}_j^{\mathrm R})\\
 &\times\prod_{j}^{n-1}
 \widetilde U_{M_j}(\overline{\mathbf{Q}}_{j+1}^{\mathrm L},\overline{\mathbf{Q}}_j^{\mathrm L};\tau_j)
 \widetilde U_{M'_j}(\overline{\mathbf{Q}}_{j+1}^{\mathrm R},\overline{\mathbf{Q}}_j^{\mathrm R};\tau_j)^*.
\end{aligned}
\label{eq:coordinate_kernel}
\end{equation}
The trace imposes $\overline{\mathbf{Q}}_n^{\mathrm R}=\overline{\mathbf{Q}}_n^{\mathrm L}$. Here $M_j$ and $M'_j$ are the surfaces occupied during interval $\tau_j$. 

\subsection{Analytic Gaussian evaluation}
\label{sec:generating}

The nuclear-coordinate integrals in Equation~\eqref{eq:coordinate_kernel} can be evaluated analytically when the molecular operator matrix elements are represented by finite polynomials.
For each operator, the local Taylor approximation is expressed as a finite polynomial in the common reference coordinates,
\begin{equation}
  P_{p,j}(\overline{\mathbf{Q}})
  \simeq\sum_{d=0}^{d_j}\frac{1}{d!}
    \sum_{k_1,\ldots,k_d}
    \left.
      \frac{\partial^d P_{p,j}}
      {\partial \overline{Q}_{k_1}\cdots\partial \overline{Q}_{k_d}}
    \right|_{\overline{\mathbf{Q}}= \mathbf 0}
    \overline{Q}_{k_1}\cdots \overline{Q}_{k_d},
  \label{eq:polynomial_operators}
\end{equation}
Here $k_1,\ldots,k_d$ label components of the common reference normal coordinates.
The derivatives are evaluated at $\overline{\mathbf{Q}}= \mathbf 0$, after expressing the property in the common reference frame.

The constant and linear terms describe the Condon and Herzberg--Teller (HT) contributions, respectively, and the same representation accommodates higher orders.

The electronic-structure calculation provides property values and Cartesian derivatives evaluated at a geometry $\mathbf R_M$ associated with electronic state $M$.
This geometry need not coincide with the common reference origin or be a stationary point.
After molecular alignment, the first-order Cartesian Taylor expansion, which gives the Condon and linear HT terms, is
\begin{equation}
 P_{p,j}(\mathbf R)\simeq P_{p,j}(\mathbf R_M)
 +\left.\frac{\partial P_{p,j}}{\partial\mathbf R}\right|_{\mathbf R=\mathbf R_M}
 (\mathbf R-\mathbf R_M).
 \label{eq:property_cartesian_taylor}
\end{equation}
To express this approximation in the common reference frame, let us define $\Delta\mathbf s^{\text{ref}}_M=\mathbf s^{\text{ref}}_0-\mathbf s^{\text{ref}}_M$, with $\mathbf s^{\text{ref}}_M$ evaluated at $\mathbf R_M$.
We set $A_M=\left.(\partial\mathbf R/\partial\mathbf s^{\text{ref}})\right|_{\mathbf R=\mathbf R_M}$, which means that, for Cartesian coordinates, $A_M=I$.
This gives
\begin{equation}
 \begin{aligned}
 &\mathbf R_0-\mathbf R_M
 \simeq A_M\Delta\mathbf s^{\text{ref}}_M,\\
 &\mathbf R-\mathbf R_M\simeq
 A_M(\Delta\mathbf s^{\text{ref}}_M+\mathbf L^{\text{ref}}\overline{\mathbf{Q}}).
 \end{aligned}
 \label{eq:property_coordinate_map}
\end{equation}
Substituting this coordinate transformation into Equation~\eqref{eq:property_cartesian_taylor} expresses the same local property approximation in the common reference normal coordinates:
\begin{equation}
 P_{p,j}(\overline{\mathbf{Q}})\simeq{}
 \left[P_{p,j}(\mathbf R_M)
 +\left.\frac{\partial P_{p,j}}{\partial\mathbf R}\right|_{\mathbf R=\mathbf R_M}
 A_M\Delta\mathbf s^{\text{ref}}_M\right] +\left.\frac{\partial P_{p,j}}{\partial\mathbf R}\right|_{\mathbf R=\mathbf R_M}
 A_M\mathbf L^{\text{ref}}\overline{\mathbf{Q}}.
 \label{eq:property_reference_reexpansion}
\end{equation}

Polynomial factors can also originate from the initial boundary.
The coordinate kernel of a harmonic density is Gaussian, whereas harmonic eigenfunctions contain Hermite polynomials multiplying a Gaussian.
For a vibrational state $\bm n$ on surface $M$,
\begin{equation}
  \psi_{M,\bm n}(\mathbf Q_M)
  \propto
    \left[
      \prod_{k}^{N}
        H_{n_k}(\sqrt{\omega_{M,k}}\,Q_{M,k})
    \right]
    \exp\!\left[
      -\frac12\mathbf Q_M^{T}
      \boldsymbol\Omega_M\mathbf Q_M
    \right],
  \label{eq:harmonic_polynomial_boundary}
\end{equation}
where $\omega_{M,k}$ is the frequency of mode $k$.
The Duschinsky transformation preserves this polynomial--Gaussian form when the eigenfunctions are expressed in the common reference coordinates.
Accordingly, for a harmonic boundary or a boundary constructed from specified harmonic eigenstates, we write
\begin{equation}
  B_p(\overline{\mathbf{Q}}^{\mathrm L}_1,\overline{\mathbf{Q}}^{\mathrm R}_1)
   =\mathcal N_B P_B(\overline{\mathbf{Q}}^{\mathrm L}_1,\overline{\mathbf{Q}}^{\mathrm R}_1)
      e^{\phi_B(\overline{\mathbf{Q}}^{\mathrm L}_1,\overline{\mathbf{Q}}^{\mathrm R}_1)},
  \label{eq:boundary_gaussian}
\end{equation}
where $\phi_B$ is quadratic and $P_B$ is a finite polynomial.

Since the trace imposes $\overline{\mathbf{Q}}^{\mathrm R}_n=\overline{\mathbf{Q}}^{\mathrm L}_n$, the independent integration coordinates can be collected into
\begin{equation}
  \mathbf x=
  \left(
    (\overline{\mathbf{Q}}^{\mathrm L}_1)^{T},
    (\overline{\mathbf{Q}}^{\mathrm R}_1)^{T},\ldots,
    (\overline{\mathbf{Q}}^{\mathrm L}_{n-1})^{T},
    (\overline{\mathbf{Q}}^{\mathrm R}_{n-1})^{T},
    (\overline{\mathbf{Q}}^{\mathrm L}_n)^{T}
  \right)^{T},
  \qquad \mathbf x\in\mathbb R^{N_p^{\mathrm{coord}}},
  \quad N_p^{\mathrm{coord}}=(2n-1)N,
  \label{eq:assembled_coordinates}
\end{equation}
with $N$ the number of retained nuclear coordinates.
The operator insertions and the boundary polynomial now form a single polynomial in $\mathbf x$,
\begin{equation}
  P_p(\mathbf x)
   =P_B(\overline{\mathbf{Q}}^{\mathrm L}_1,\overline{\mathbf{Q}}^{\mathrm R}_1)
      \prod_{j}^{n}
        P_{p,j}(\overline{\mathbf{Q}}^{\mathrm L}_j,\overline{\mathbf{Q}}^{\mathrm R}_j).
  \label{eq:pathway_polynomial}
\end{equation}
Each factor $P_{p,j}$ depends only on the coordinate selected by its ket or bra action.

Substituting the propagator exponents and the boundary exponent into the integrand, and collecting terms in the independent coordinates $\mathbf x$, gives one quadratic form,
\begin{equation}
  \begin{aligned}
    \Phi_p(\mathbf x)
      ={}&\phi_B(\overline{\mathbf{Q}}^{\mathrm L}_1,\overline{\mathbf{Q}}^{\mathrm R}_1)
        +\sum_{j}^{n-1}\Big[
          \phi_{M_j}(\overline{\mathbf{Q}}^{\mathrm L}_{j+1},\overline{\mathbf{Q}}^{\mathrm L}_j;\tau_j)
          +\phi_{M'_j}(
             \overline{\mathbf{Q}}^{\mathrm R}_{j+1},
             \overline{\mathbf{Q}}^{\mathrm R}_j;\tau_j)^*\Big]\\
      ={}&-\frac12\mathbf x^{T}\mathbf A_p\mathbf x
          +\mathbf b_p^{T}\mathbf x+\alpha_p.
  \end{aligned}
  \label{eq:gaussian_assembly}
\end{equation}
Here $\mathbf A_p$, $\mathbf b_p$, and $\alpha_p$ are the quadratic, linear, and constant coefficients obtained by collecting the boundary and propagator exponents.

Collecting the scalar normalization factors into $\mathcal N_p$, Equation~\eqref{eq:coordinate_kernel} therefore reduces to
\begin{equation}
  K_p(\boldsymbol\tau)
   =\mathcal N_p\int_{\mathbb R^{N_p^{\mathrm{coord}}}}
       \mathrm d^{N_p^{\mathrm{coord}}}\mathbf x\,
       P_p(\mathbf x)
       \exp\!\left[
         -\frac12\mathbf x^{T}\mathbf A_p\mathbf x
         +\mathbf b_p^{T}\mathbf x+\alpha_p
       \right].
  \label{eq:gaussian_kernel}
\end{equation}
To evaluate this polynomial-weighted integral, we introduce an auxiliary source $\boldsymbol\xi$ and define the Gaussian generating function
\begin{equation}
  \begin{aligned}
    Z_p(\boldsymbol\xi;\boldsymbol\tau)
    ={}&\mathcal N_p\int\mathrm d^{N_p^{\mathrm{coord}}}\mathbf x\,
       \exp\!\left[
         -\frac12\mathbf x^{T}\mathbf A_p\mathbf x
         +(\mathbf b_p+\boldsymbol\xi)^{T}\mathbf x
         +\alpha_p\right]\\
    ={}&\mathcal N_p\frac{(2\pi)^{N_p^{\mathrm{coord}}/2}}{\sqrt{\det \mathbf A_p}}
       \exp\!\left[
         \alpha_p+\frac12(\mathbf b_p+\boldsymbol\xi)^{T}
           \mathbf A_p^{-1}(\mathbf b_p+\boldsymbol\xi)
       \right].
  \end{aligned}
  \label{eq:generating_function}
\end{equation}
The determinant factor denotes the Gaussian branch, its phase-safe evaluation through accretive Schur pivots is detailed in Section~\ref{app:gaussian_determinant}.

Differentiation with respect to the source reproduces powers of the integration coordinates:
\begin{equation}
  P_p(\partial_{\boldsymbol\xi})
    e^{\boldsymbol\xi^{T}\mathbf x}
   =P_p(\mathbf x)
    e^{\boldsymbol\xi^{T}\mathbf x}.
  \label{eq:polynomial_source_identity}
\end{equation}
Applying this identity inside the generating integral gives
\begin{equation}
  K_p(\boldsymbol\tau)
   =\left.
      P_p(\partial_{\boldsymbol\xi})
      Z_p(\boldsymbol\xi;\boldsymbol\tau)
    \right|_{\boldsymbol\xi=0}.
  \label{eq:kernel_from_generator}
\end{equation}
Substitution into Equation~\eqref{eq:kernel_weight_decomposition} yields the expression
\begin{equation}
    F(\mathbf y)=\sum_p c_p
       \int_{\boldsymbol\tau\geq0}\mathrm d\boldsymbol\tau\,
       W_p(\boldsymbol\tau;\mathbf y)
       \left.
         P_p(\partial_{\boldsymbol\xi})
         Z_p(\boldsymbol\xi;\boldsymbol\tau)
       \right|_{\boldsymbol\xi=0}.
  \label{eq:final_working_expression}
\end{equation}
The molecular kernels can be reused when the field timings or observation parameters change without modifying the molecular Hamiltonian.

Electronic damping can be introduced by multiplying the temporal weight $W_p$ by $\exp(-\gamma_{MM'}\tau)$ for each interval of duration $\tau$.
If $M \ne M'$, $\gamma_{MM'}$ is the coherence damping rate, while, when $M=M'$, it describes the loss of population from electronic state $M$.
This phenomenological loss term does not describe population transfer into other electronic states.
Vibrational pure damping instead damps coherences between vibrational levels or their populations. 
It generally change the Gaussian structure of the nuclear propagator in \Eqn{\eqref{eq:kernel_from_generator}} so, for this reason, the present treatment is restricted to coherent vibrational evolution.

To summarize, a spectroscopic process is first defined through the molecular operators associated with the field interactions and observations, which determine the ordered response in \Eqn{\eqref{eq:ordered_interactions}}.
Expanding the interaction commutators generates the corresponding chronological pathways, whose contributions separate into molecular kernels $K_p$ and temporal weights $W_p$.
The temporal weights are constructed from the field factors and the observation conditions, accounting for experimental delays and the time- or frequency-domain representation.
Within the harmonic approximation, the molecular kernels are evaluated analytically using Gaussian generating functions and their derivatives.
The final response is obtained by combining these contributions and integrating over the intervals between successive events, as expressed in \Eqn{\eqref{eq:final_working_expression}}.
\section{Computational Details}
\label{sec:computational}
The formulation was implemented in \textsc{ARIES}, extending our code for Raman spectroscopy~\cite{Bianchi2026ARIES,Bianchi2026arbitrary,BIANCHI2026temperature}.

\subsection{Definition of the experiment}
\label{sec:computational_interactions}

ARIES calculations are defined by the molecular surfaces and transition properties, the sequence of light--matter interactions and observations, and the desired spectroscopic quantity.
The initial state and, for projected amplitudes, the final vibrational state are specified independently of the experimental conditions.
Fields can be continuous-wave, impulsive, or Gaussian, with specified frequencies, amplitudes, phases, polarizations, and propagation directions.
Observation times and pulse delays can be fixed, scanned, or selected for a Fourier transform.

\begin{figure}[!htbp]
 \centering
 \includegraphics[width=\linewidth]{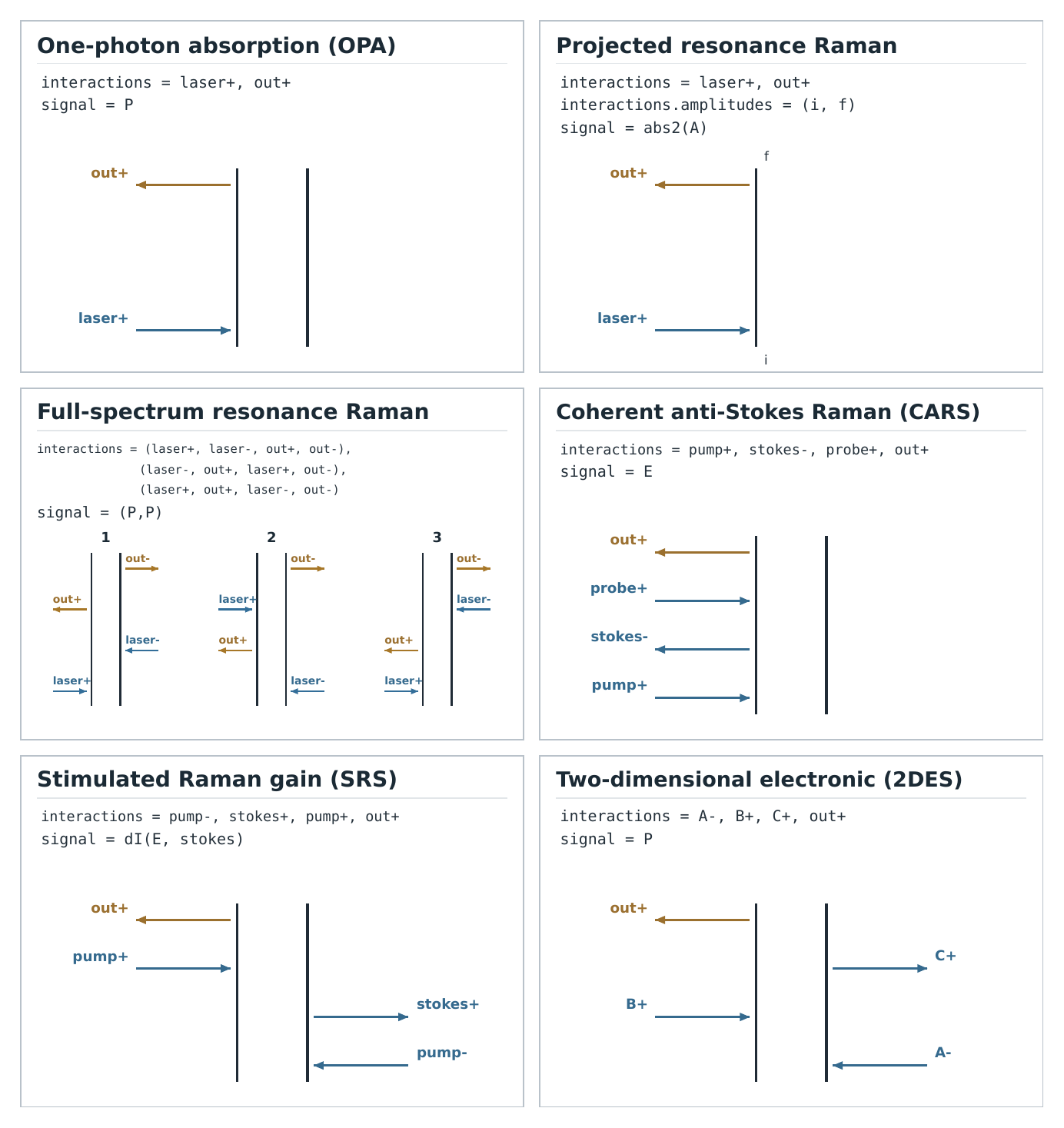}
 \caption{Experimental specifications and representative molecular pathways in ARIES.
The interaction and acquisition declarations are shown for OPA, projected RR, full-spectrum RR, CARS, SRS, and 2DES, together with illustrative molecular pathways.
 Blue arrows represent applied-field interactions and ochre arrows represent observable-operator insertions.
 Projected RR resolves selected states, whereas the full-spectrum RR panel illustrates a two-time correlation.
 }
 \label{fig:aries_input_pathways}
\end{figure}

ARIES automatically generates the molecular pathways associated with the specified interactions, considering all allowed chronological orderings and ket/bra assignments while respecting the ordering constraints imposed by observations.
Figure~\ref{fig:aries_input_pathways} illustrates the ARIES declarations and representative molecular pathways for OPA, projected and two-observation RR, CARS, SRS, and 2DES.

For resonance Raman, ARIES can provide both state-resolved projected amplitudes and a two-observation correlation.
As discussed in Section~\ref{sec:theory_pathways}, the relationship between projected amplitudes and correlation functions follows from the insertion of a complete set of final states.
For Raman scattering, this correspondence can be expressed in terms of the polarizability correlation function, as discussed by Lee.\cite{Lee1992}
The correlation function can be written as
\begin{equation}
\left\langle
\hat\alpha_{\rho\sigma}^\dagger(t)
\hat\alpha_{\mu\nu}(t')
\right\rangle_0
=
\sum_{\bm f}
\alpha_{\bm f\bm0, \mu\nu}
\left(\alpha_{\bm f\bm0,\rho\sigma}\right)^*
e^{-\mathrm i
(\sbar\omega_{\bm f}-\sbar\omega_{\bm0})(t-t')}.
\label{eq:raman_completeness}
\end{equation}
Here $\hat\alpha$ is the frequency-dependent Raman scattering operator, and $\alpha_{\bm f\bm0,\mu\nu}$ denotes its transition matrix element.
The dependence on the incident laser frequency is implicit in these quantities.
The Raman shift can be resolved by taking the Fourier transform of time difference $t-t'$.
The two-observation formulation therefore provides the full Raman spectrum without explicitly enumerating the final vibrational states.~\cite{Gordon1965}
Furthermore, temperature effects can be included through the direct evaluation of the thermal correlation function, avoiding an explicit sum over thermally populated initial states.\cite{ChanPage1983,BIANCHI2026temperature}
Alternatively, the individual transition polarizabilities $\alpha_{\bm f\bm0}^{\mu\nu}$ can be calculated using the conventional time-independent sum-over-states approach or its time-dependent formulation.~\cite{Baiardi2014RR}

\subsection{Numerical validation}
\label{sec:numerical_validation}

A synthetic harmonic model involving two electronic energy surfaces of a nonlinear triatomic system composed of one nitrogen atom and two hydrogen atoms was used for the numerical validation.
Both potentials were specified at the ground-state equilibrium geometry, where the excited-state potential has a non-null gradient that accounts for the displacement between the two harmonic minima.
Diagonalization of the mass-weighted force-constant matrices gave vibrational wavenumbers of 1071.84, 1762.84, and \icm{1994.78} for the ground state and 1074.22, 1813.40, and \icm{1970.75} for the excited state.
The transition dipole moment was expanded to first order to include HT contributions.
The model parameters are provided in the data archive referenced in the Data Availability Statement.

OPA, CARS, and SRS were compared with UFSS version 0.2.5~\cite{RoseKrich2019UF2,RoseKrich2021Open,RoseKrich2021Diagrams}, using Gaussian laser pulses and pulses in the impulsive limit.
The rephasing and non-rephasing 2DES contributions were compared in the impulsive limit.
The molecular orientation was fixed, all polarizations were along $X$, and propagation directions were along $+Z$.
The electronic damping was \icm{170}.
Where present, fields $A$, $B$, and $C$ had carrier frequencies of \icm{23289.87}, \icm{23399.61}, and \icm{23509.35}, amplitudes of 0.8, 0.7, and 0.6 atomic units, and phases of 0.2, 0.05, and $-0.1$ rad.
Gaussian field envelopes had a standard deviation of 0.5 atomic time units (0.01209~fs).

The detected-frequency grid contained 121 points from \icm{20656.95} to \icm{25924.34}.
Impulsive CARS used successive pulse-center delays of 0.5 and 5~fs, and impulsive SRS used a 5~fs pump--probe delay.
The associated Gaussian delays were set to 0.25 atomic time units ($6.04\times 10^{-3}$~fs).
For 2DES, the first delay was sampled at 0, 0.5, and 1~fs, and the second delay was fixed at 5~fs.

The UFSS reference model was constructed independently from the same harmonic surfaces and transition properties used by ARIES.
Coordinate and momentum matrices were generated using native UFSS harmonic-oscillator ladder operators and used to assemble the coupled quadratic Hamiltonians and linear HT transition-dipole operators.
Quadratic operator matrix elements were evaluated in an oscillator basis before truncation, centered midway between the two harmonic minima, with its frequencies and directions obtained from the matrix geometric mean of the mass-weighted force-constant matrices.
UFSS represents nuclear motion in a truncated basis of harmonic-oscillator states.
The retained states satisfy
\begin{equation*}
 \sum_k n_k\omega_k^{\mathrm{b}}\leq C\omega_{\min}^{\mathrm{b}},
 \label{eq:vibrational_basis_cutoff}
\end{equation*}
where $n_k$ is the number of quanta associated to mode $k$ and $\omega_{\min}^{\mathrm{b}}$ is the lowest reference frequency.
This energy cutoff removes high-energy basis states while retaining all vibrational modes and their couplings.
The calculations used $C=14$ for Gaussian excitation and $C=16$ for impulsive excitation, corresponding to 281 and 399 basis states per electronic surface, respectively.

Gaussian field envelopes were sampled at 12289 equally spaced points from $-10\sigma$ to $+10\sigma$.
The detection-time grids had a maximum spacing of 0.25 atomic time units and covered at least 80 electronic damping lifetimes at positive times.
Requested detection frequencies coincided with Fourier-grid frequencies.
Numerical convergence was examined by varying the vibrational cutoff, Gaussian pulse sampling, detection-time spacing, and time window separately.
For ARIES, the number of time-integration quadrature points was increased, and successive results were compared. 
The calculation was considered converged when the relative root-mean-square-error (RMSE) fell below $10^{-6}$ and this result was used for the comparisons.

The comparisons used the complex detected polarizations for OPA, CARS, and 2DES, and the real interference signal for SRS.
For sampled responses $S_j$ and reference values $S_j^{\mathrm{ref}}$, the RMSE and the peak-normalized maximum error were defined as
\begin{equation}
 \varepsilon_\text{RMSE}=
 \frac{\left[\sum_j|S_j-S_j^{\mathrm{ref}}|^2\right]^{1/2}}
      {\left[\sum_j|S_j^{\mathrm{ref}}|^2\right]^{1/2}},
 \qquad
 \varepsilon_{\text{max}}=
 \frac{\max_j|S_j-S_j^{\mathrm{ref}}|}
      {\max_j|S_j^{\mathrm{ref}}|}.
 \label{eq:validation_errors}
\end{equation}

\paragraph{Raman amplitudes and the full-spectrum Raman.}
\label{sec:multitime_validation}
The Raman validation proceeded in two steps.
First, the one-time projected amplitudes were checked against our previous RR implementation~\cite{Bianchi2026arbitrary}. 
Both implementations enumerated all final states with up to eight total vibrational quanta.
Then the two-observation correlation was then evaluated and its Raman spectrum compared with the explicit final-state sum. 
All three chronological regions of the field times relative to the observations were included, the corresponding interactions are visible in Figure~\ref{fig:aries_input_pathways}.  
All calculations used the same three-mode FCHT model, an incident wavenumber of \icm{23289.87} and an electronic damping of \icm{170}. 
All three spectra used Lorentzian broadening with a HWHM of \icm{10}. 

\subsection{Rhodamine 6G}
\label{sec:r6g_computational}

\begin{figure}[ht]
 \centering
 \includegraphics[width=0.75\linewidth]{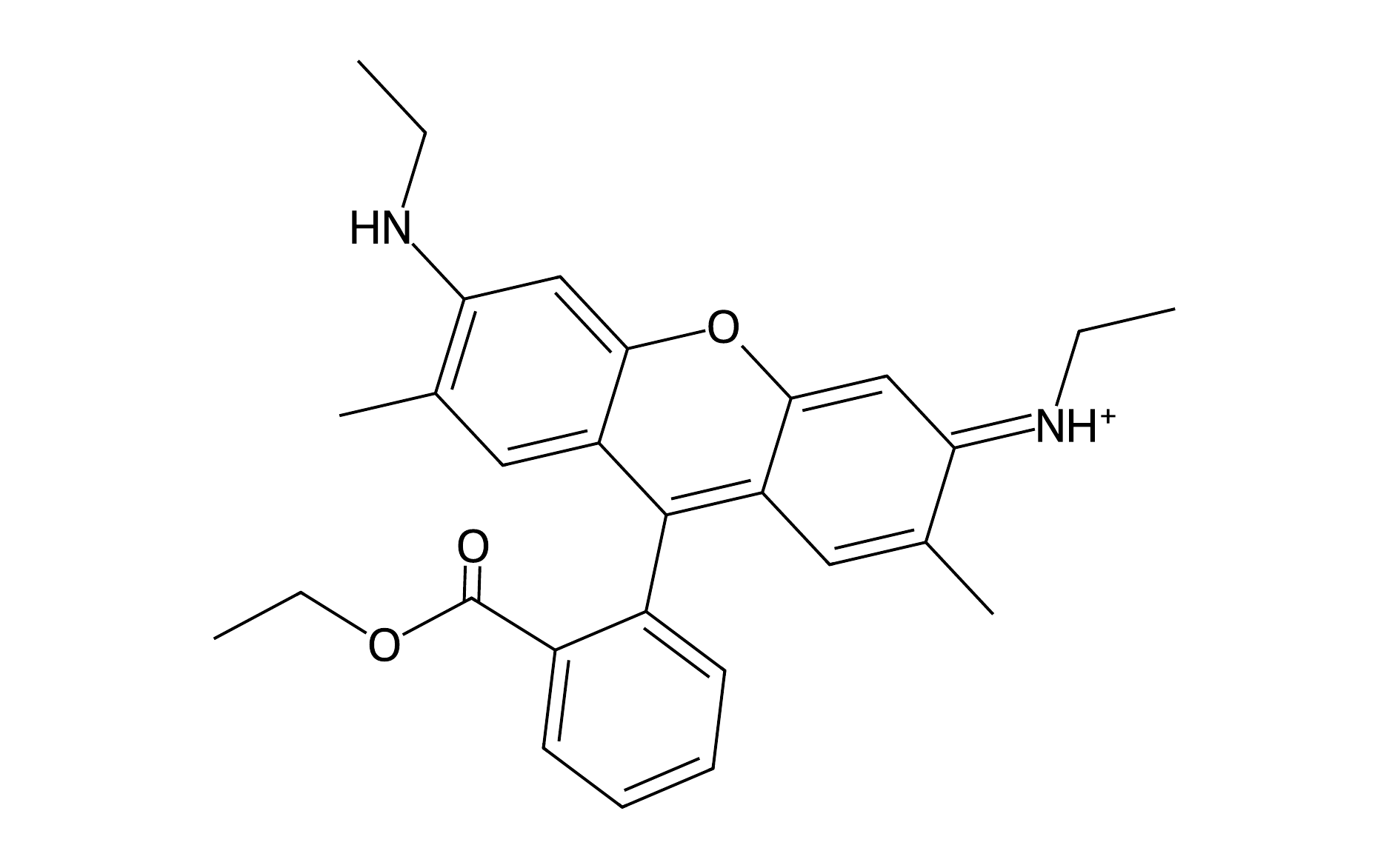}
 \caption{Chemical structure of rhodamine 6G.}
 \label{fig:r6g_geometry}
\end{figure}
Ground- and first-excited-state equilibrium geometries and harmonic force fields of rhodamine 6G (R6G) were calculated with CAM-B3LYP/jun-cc-pVTZ~\cite{Yanai2004,Papajak2011}, using IEF-PCM methanol solvation.~\cite{Cances1997,Tomasi2005}
The chemical structure of R6G is shown in Figure~\ref{fig:r6g_geometry}. 
The overlap of the ground and excited state geometries are shown in \FigSI{1} to illustrate the rotation of the ethoxycarbonyl group, associated with a significant change in the C$^{\text{Ph}}$--C$^{\text{Ph}}$--C--O dihedral angle upon excitation.
For the optimization and frequency calculation of the first excited singlet, its time-dependent (TD-DFT) extension was employed. 
Gaussian calculations~\cite{GDV} employed the SuperFine integration grid and tight SCF convergence. 
All vibrational frequencies were positive for both optimized structures, confirming that they correspond to local minima.
Transition dipole moments and their first Cartesian derivatives were evaluated at the excited-state equilibrium geometry.

Given the molecular flexibility, we also considered an internal-coordinate model. 
A common redundant set of primitive internal coordinates was generated using \texttt{geomeTRIC}~\cite{wang2016geometry}.
A non-redundant set of delocalized internal coordinates (DICs) was then constructed by singular value decomposition of the primitive Wilson $B$ matrix at the geometry of the excited state.~\cite{Cerezo2013Internal,Baiardi2015Internal,Baiardi2016Internal}

The simulations retained all 186 modes,  full Duschinsky mixing, and linear HT terms.
Electronic dephasing was set to \icm{170} and the excited-state population decay rate to \icm{340} for all the calculations.
The calculated harmonic 0--0 transition of the internal-coordinate model is \icm{21400.43}, while for the Cartesian coordinates it is \icm{21422.77}.
The vibrational frequencies and normal modes are determined separately in each coordinate representation and may differ slightly.

For the RR, CARS, and SRS figures, the calculated Raman-shift axes are multiplied by a common empirical factor of 0.97 for comparison with experiment.
This corresponds to the standard scaling of harmonic frequencies.

The cartesian and internal coordinate OPA spectra were compared with the absorption spectrum of R6G in methanol measured by Nag and Goswami, with a visible maximum at 528 nm.\cite{Nag2009}.
The calculations used a Gaussian broadening with a half-width at half-maximum (HWHM) of \icm{300} and a detection grid spanning \icm{15000--65000} in \icm{10} steps.

For RR, the two-observation and projected-amplitude calculations use an incident wavenumber of \icm{21258.03} corresponding to a detuning of \icm{-142.4}.
This reproduces the detuning of the 532 nm laser used by Matousek and coworkers~\cite{Matousek2002} when the absorption maximum at 528 nm is taken as the experimental 0--0 reference.
A Lorentzian broadening with a HWHM of \icm{20} was applied to the spectra.
The projected-amplitude sum retains 186 fundamentals, 186 first overtones, and 17,205 binary combinations while the two-observation calculation includes the full harmonic final-state sum.

The pulse conditions for the CARS simulation follow the semi-empirical calculation of Niu and Lee~\cite{Niu2012CARS}.
The experimental spectrum is from Prince and coworkers, who used pump, Stokes, and probe wavelengths of 509, 556 and 795~nm, respectively.\cite{Prince2006CARS}
The calculated wavenumbers for the pump, Stokes, and probe are of 22196.80, 20641.45, and \icm{15050.43}, respectively.
Their Gaussian spectral bandwidths (FWHM) are respectively set to \icm{500}, \icm{275}, and \icm{15}.
The Stokes wavelength was chosen to give a pump--Stokes separation of \icm{1555.35}, close to a strong calculated fundamental.
Pump and Stokes centers coincide while probe delays of 200, 500, 700, and 1000 fs were tested.
The anti-Stokes shifts span \icm{1100--1750} in \icm{2} steps.
The calculated intensities are convolved with Gaussian broadening functions with a 14 cm$^{-1}$ full width at half maximum (FWHM) before display.

For SRS, to reproduce the condition of the 400 fs  measurements of Frontiera and coworkers~\cite{Frontiera2008FSRS}, we set Gaussian pump and probe pulse durations to 600 and 10 fs, respectively.
The experimental 540 nm laser is matched by a calculated pump wavenumber of \icm{21068.95} (474.63 nm), representing a detuning of \icm{-331.48}.
Stokes shifts are sampled from 200 to \icm{1800} in \icm{10} steps.

Finally, for 2DES, impulsive rephasing and nonrephasing polarizations are evaluated at a waiting time of 10 fs with parallel polarizations and isotropic orientational averaging.
The fields had a common wavenumber of \icm{21590.79} (463.16~nm).
The two-surface, full-mixing FCHT model includes ground-state bleach and stimulated emission, without higher-manifold excited-state absorption.
Gaussian broadening with a HWHM of \icm{100} was applied on both axes.
\section{Results and Discussion}
\label{sec:results}
\subsection{Numerical validation}
\label{sec:validation_results}

\subsubsection{OPA, CARS, SRS, 2DES}
\label{sec:ufss_results}

\Tab{\ref{tab:ufss_validation}} summarizes the comparisons between ARIES and UFSS for the three-mode model described in the section on the Methodology.
It includes OPA, CARS, and SRS with Gaussian pulses and in the impulsive limit, as well as the rephasing and non-rephasing 2DES contributions in the impulsive limit.
The Gaussian calculations also include overlapping pulses, testing the treatment of different chronological interaction sequences.

\begin{table}[htbp]
 \centering
 \caption{Agreement between ARIES and UFSS for the three-mode model. Errors are defined in \Eqn{\eqref{eq:validation_errors}}. The 2DES comparisons use impulsive fields and include all three sampled excitation delays and 121 detected frequencies. SRS entries compare the real interference signal while the remaining entries compare complex polarizations.}
 \label{tab:ufss_validation}
 \begin{tabular}{llrr}
  \toprule
  Response & Fields & $\varepsilon_\text{RMSE}$ & $\varepsilon_{\text{max}}$ \\
  \midrule
    OPA & Impulsive & $2.78\times10^{-7}$ & $3.88\times10^{-7}$ \\
  OPA & Gaussian & $2.55\times10^{-7}$ & $3.33\times10^{-7}$ \\
  CARS & Impulsive & $1.09\times10^{-6}$ & $8.00\times10^{-7}$ \\
  CARS & Gaussian & $2.17\times10^{-7}$ & $1.84\times10^{-7}$ \\
  SRS & Impulsive & $9.68\times10^{-7}$ & $6.16\times10^{-7}$ \\
  SRS & Gaussian & $1.88\times10^{-7}$ & $1.49\times10^{-7}$ \\
  2DES, rephasing & Impulsive & $9.01\times10^{-7}$ & $7.81\times10^{-7}$ \\
  2DES, nonrephasing & Impulsive & $1.09\times10^{-6}$ & $7.92\times10^{-7}$ \\

  \bottomrule
 \end{tabular}
\end{table}

The relative RMSEs range from $1.88\times10^{-7}$ to $1.09\times10^{-6}$.

The numerical stability of these comparisons was assessed through refinements of both programs (Tables~S1--S5 in the Supporting Information).
For UFSS, increasing the vibrational basis cutoff $C$, defined in \Eqn{\ref{eq:vibrational_basis_cutoff}}, from 14 to 16 gave relative RMSEs of approximately $10^{-8}$ for the CARS and SRS responses with Gaussian pulses.
For the calculations with impulsive pulses, increasing the cutoff from 16 to 18 gave relative RMSEs below $8.3\times10^{-7}$.
Doubling the Gaussian pulse sampling from 6145 to 12289 points gave relative RMSEs of $5.75\times10^{-7}$ for CARS and $5.16\times10^{-7}$ for SRS.
Refining the Gaussian detection-time spacing from 0.5 to 0.25 atomic time units produced relative RMSEs below $2.8\times10^{-8}$, while extending the time window produced relative RMSEs below $3.1\times10^{-11}$.
These variations show the numerical stability of the UFSS results.
Unlike UFSS, ARIES does not rely on a truncated vibrational basis, since the vibrational contributions are evaluated analytically within the harmonic approximation.
So numerical convergence was assessed by increasing the number of quadrature points used for the time integrations.
The final refinement gave relative RMSEs between $1.88\times10^{-7}$ and $9.53\times10^{-7}$.
Together, these tests confirm the excellent agreement between the two implementations, with relative differences of the order of \(10^{-6}\) or smaller.

\subsubsection{Projected-amplitude and full-spectrum Raman calculations}
\label{sec:rr_validation_results}

\begin{figure}[htbp]
 \centering
 \includegraphics[width=\linewidth]{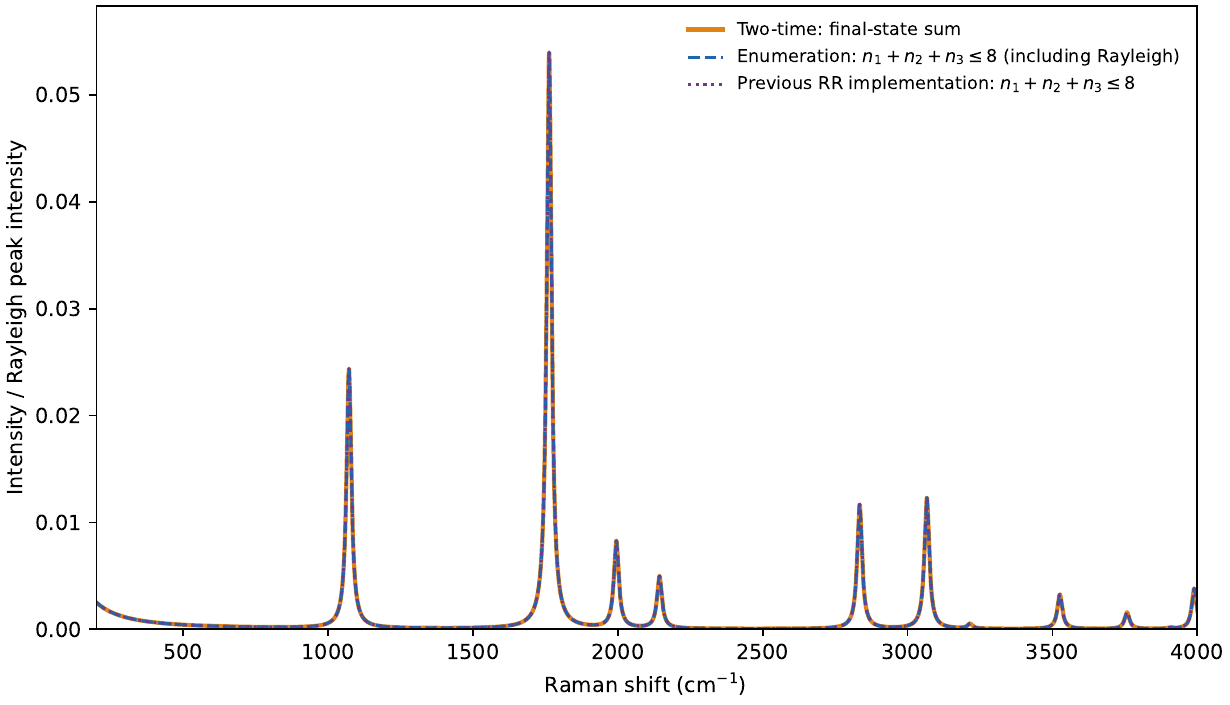}
 \caption{Three-mode Raman spectra from the present projected-amplitude calculation, our previous RR implementation, and the directly evaluated two-observation correlation.  
 Both explicit enumerations include final states up to eight total vibrational quanta. 
 A Lorentzian broadening function with a HWHM of \icm{10} has been applied. 
 }
 \label{fig:multitime_raman_validation}
 
\end{figure}

\Fig{\ref{fig:multitime_raman_validation}} compares the Raman spectra obtained with the present projected-amplitude and full-spectrum calculations with our previous RR implementation~\cite{Bianchi2026arbitrary}. All calculations use the same three-mode FCHT model, retaining the full Duschinsky transformation and linear HT contributions. Both state-resolved calculations include all final vibrational states satisfying $n_1+n_2+n_3\leq8$.

Using the previous RR implementation as the reference, the present projected-amplitude calculation gives a relative RMSE of $2.48\times10^{-8}$ and a peak-normalized maximum error of $2.42\times10^{-8}$ over the displayed range of \icm{200--4000}, according to \Eqn{\eqref{eq:validation_errors}}.
Visually, there is no notable difference and the two spectra overlap on the scale of the figure.

The full-spectrum calculation includes the final-state sum implicitly through integration of the two-observation molecular correlation over the electronic times and Fourier transformation of the observation-time separation. 
Compared to the projected-amplitude results obtained with the previous RR implementation, the corresponding relative RMSE and peak-normalized maximum error are $2.07\times10^{-4}$ and $1.43\times10^{-4}$.

\subsection{Rhodamine 6G}
\label{sec:r6g_applications}

These preliminary results support the validation of the approach proposed here, although they concern simple, idealized cases.
R6G is a more challenging case because of its size and flexibility, and it also allows direct comparison with experimental observables.
As is customary in both experimental and theoretical studies, we first analyze its absorption spectrum.
Experimentally, the spectrum helps identify the appropriate pump wavelength.
In the calculations, it provides an initial assessment of the electronic-structure model and a reference for choosing the excitation and detuning parameters.

\subsubsection{One-photon absorption}
\label{sec:r6g_opa_results}

\begin{figure}[htbp]
 \centering
 \includegraphics[width=\linewidth]{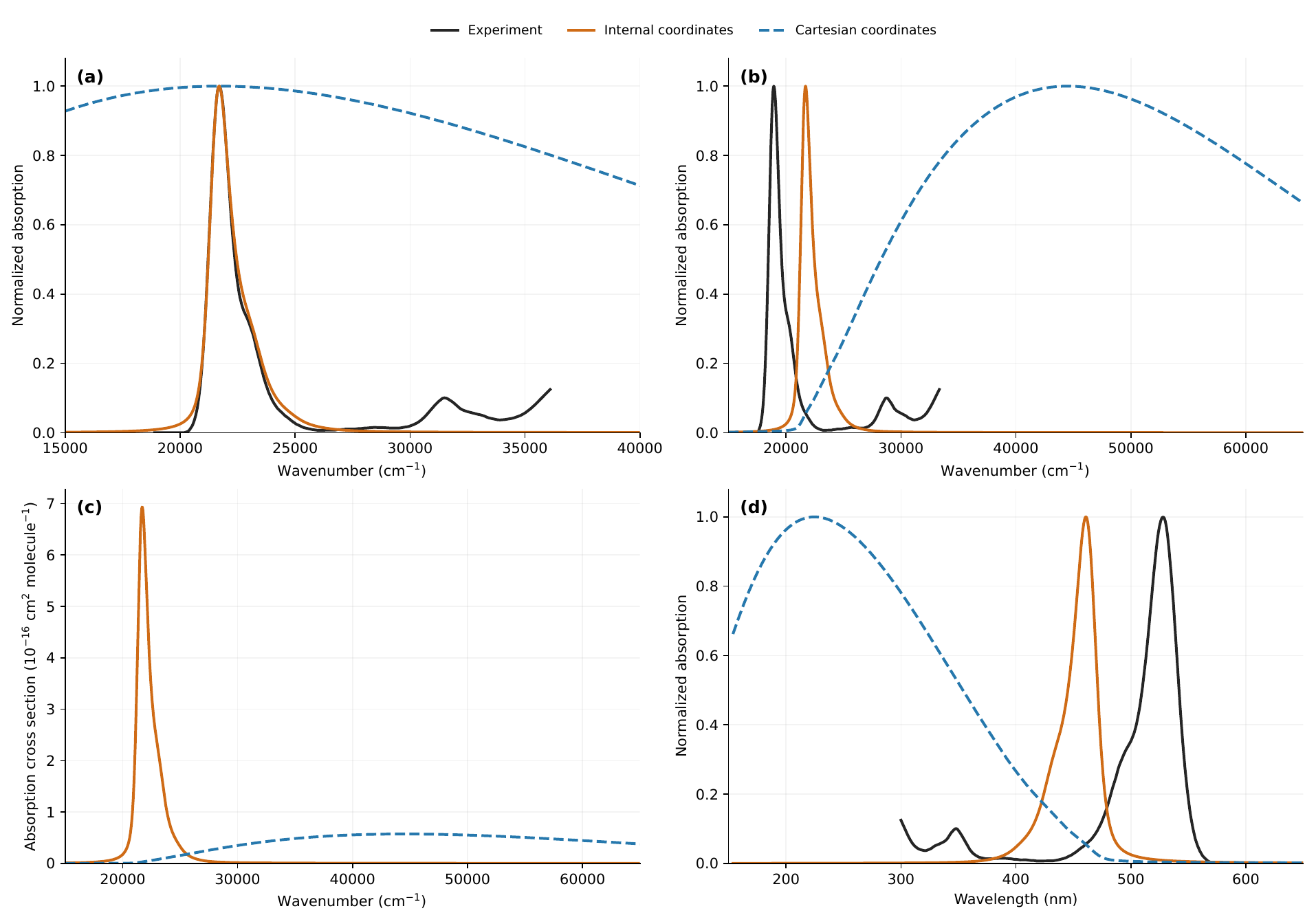}
 \caption{OPA spectra of R6G in methanol calculated using Cartesian and internal coordinates, compared with the experimental spectrum of Ref.~\citenum{Nag2009}.
(a) Individually normalized spectra, with the Cartesian and experimental maxima aligned to the internal-coordinate maximum for a band-shape comparison.
(b) Normalized spectra without shifting.
(c) Calculated spectra on a common absolute scale.
(d) Unshifted normalized spectra plotted against wavelength.
The calculated spectra use a Gaussian broadening function with a HWHM of \icm{300}.
Each normalized spectrum is divided by its own maximum over the full calculated or experimental grid.}
 \label{fig:r6g_opa_comparison}
\end{figure}

The structural change accompanying the S$_0 \rightarrow$S$_1$ transition involves a substantial rotation of the ethoxycarbonyl moiety, primarily associated with a change in the C$^{\text{Ph}}$--C$^{\text{Ph}}$--C--O dihedral angle.
By construction, this torsional displacement is represented more locally by curvilinear internal coordinates.
For this reason, we first compare Cartesian and internal-coordinate spectra with the experimental spectrum from Ref.~\citenum{Nag2009} as a reference.
To facilitate comparison of the band shapes, all maxima are aligned in \Fig{\ref{fig:r6g_opa_comparison}}(a), while the unshifted spectra are shown in panels (b) and (d).

The dominant calculated maxima occur near \icm{44490} and \icm{21700} for Cartesian and internal coordinates, respectively.
The comparison on a common absolute scale in \Fig{\ref{fig:r6g_opa_comparison}}(c) shows that the Cartesian band is broad and flat, whereas the internal-coordinate spectrum is narrower and reproduces the experimental profile more closely.
The weak vibrational progression obtained with Cartesian coordinates supports the use of internal coordinates for this model.
As a consequence, only internal coordinates were considered for the rest of the analysis.

As a sensitivity test, we also excluded the lowest-frequency reference mode from the internal-coordinate OPA calculation.
This mode has a frequency of \icm{7.5258} and a comparatively large displacement (see \FigSI{3}).
With a Gaussian broadening HWHM of \icm{135}, the overall envelope remains similar, while the maximum shifts from \icm{21630} to \icm{21350} (Figure~S4 in the Supporting Information).
Because excluding this mode mainly shifts the envelope, we chose to retain it and work with the full-dimensional model.

\subsubsection{Resonance Raman scattering}
\label{sec:r6g_rr_amplitude_results}

\begin{figure}[htbp]
\centering
\includegraphics[width=\linewidth]{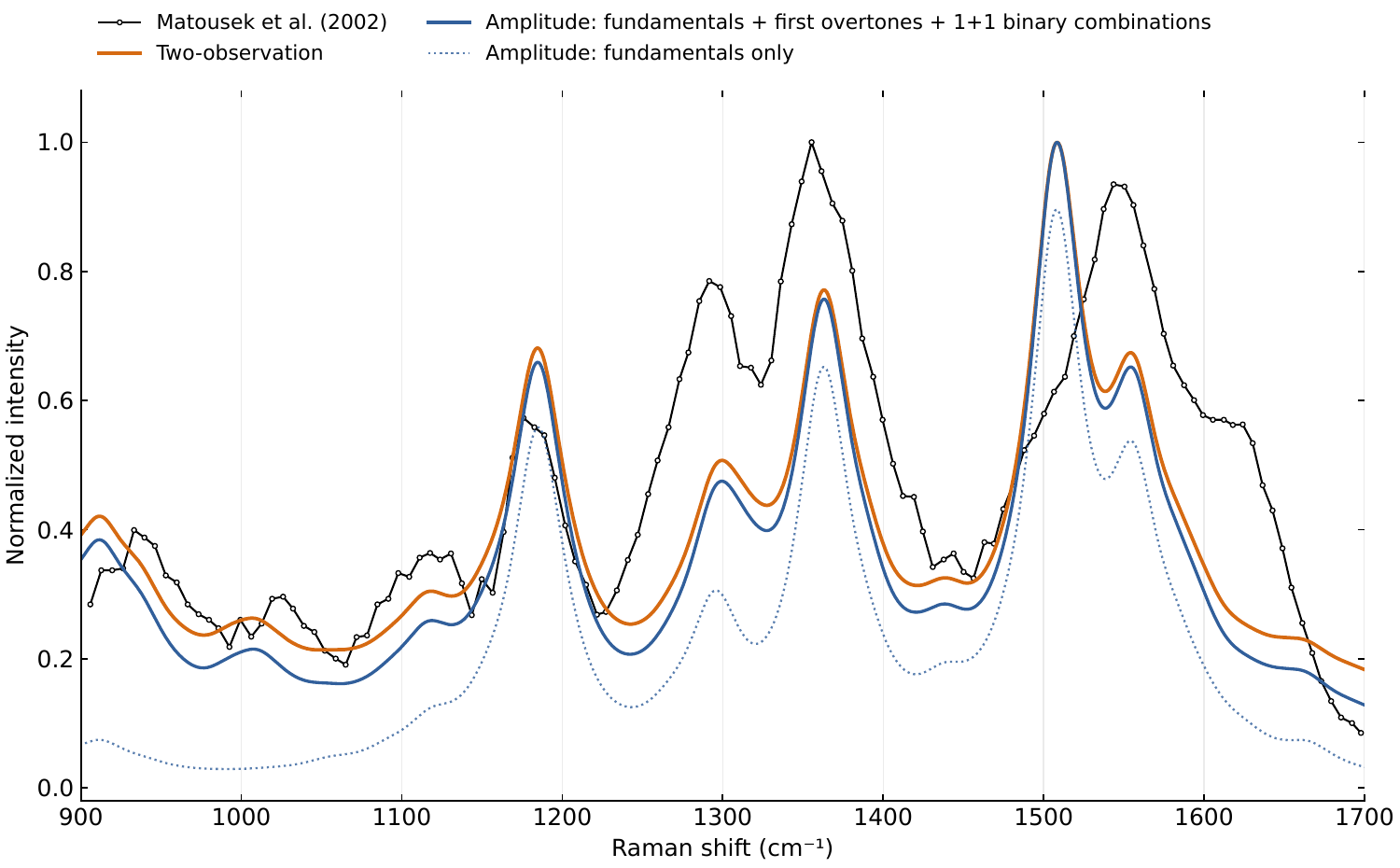}
\caption{R6G resonance Raman spectra from the full two-observation correlation and projected-amplitude sums, compared with the spectrum digitized from Matousek and co-workers~\cite{Matousek2002}.
The amplitude calculation includes fundamentals, first overtones, and `1+1' binary combinations.
The calculations use a detuning of \icm{-142.4} relative to the assumed 0--0 transition, electronic damping of \icm{170}, and Lorentzian broadening with a HWHM of \icm{20}.
The calculated Raman-shift axes have been multiplied by 0.97.}
\label{fig:r6g_rr_comparison}
\end{figure}

In \Fig{\ref{fig:r6g_rr_comparison}}, the full spectrum obtained through the two-observation correlation in \Eqn{\eqref{eq:two_observation_expansion}} is shown together with projected-amplitude spectra for selected sets of final states and the measured spectrum from Matousek and co-workers.~\cite{Matousek2002}
The two-observation correlation includes the full harmonic final-state sum, whereas the
projected-amplitude calculation contains 186 fundamentals, 186 first overtones,
and 17,205 two-mode combination.

With a Lorentzian broadening half-width of \icm{20}, the main band pattern is already well defined when fundamentals are included. 
The non-fundamental transitions mainly broaden and redistribute intensity, especially in the \icm{900--1400} region, where the vibrational-state density is high. 
This behavior is consistent with the dominance of fundamental transitions often found in RR spectra of molecules with little or no symmetry.

Rhodamine 6G is challenging for resonance Raman measurements because of its strong fluorescence.
For this reason, Matousek and coworkers~\cite{Matousek2002} used Kerr gating~\cite{Matousek1999KerrGating,DArcangelo2025} to suppress this fluorescence and their spectrum was used for comparison.

In order to match the experimental data, the calculated Raman shifts were scaled by a factor of 0.97, chosen based on standard values used to correct harmonic frequencies and to fit best the recorded band-shape.
Overall, we note a very good agreement in the prediction, shown in \Fig{\ref{fig:r6g_rr_comparison}}, with most patterns well reproduced.
Inclusion of two-quanta transitions is especially critical below \icm{1150}, showing that this region is dominated by non-fundamental contributions.
The doublet observed in the \icm{1220--1450} region is also well reproduced, albeit slightly underestimated.
While it would seem that the shape between 1500 and \icm{1700} is predicted quite satisfactorily except for an underestimation of about \icm{50} from theory, a closer inspection reveals that the main peak is flanked by two shoulders, whose positions both match computed transitions.
It would thus appear that the red-wing shoulder is overestimated, while the higher-energy transitions are both underestimated by simulations.
Such discrepancies could be caused by a slightly off resonance condition compared to experiment or in the choice of the damping factor.
Another possible source of errors could be in the choice of the electronic structure calculation, in particular the exchange-correlation functional.
Further investigations would require extensive calculations with different simulation parameters, as well as checking if intensity artifacts are present in the experimental data, a work beyond the scope of the present work.

Nevertheless, the present comparison shows very satisfactory results from our simulations, with even minute details of the experimental band-shapes correctly reproduced.
This is encouraging to explore multi-pulses processes, where the combination of more processes complicate significantly the modeling and raise the risk of error.

\subsubsection{Coherent anti-Stokes Raman scattering}
\label{sec:r6g_cars_results}

In femtosecond/picosecond CARS, short pump and Stokes pulses prepare a vibrational coherence, which is read out by a longer, narrow-band probe pulse.
The spatial separation of the CARS signal from fluorescence is particularly convenient in the case of R6G, as discussed by Prince and co-workers~\cite{Prince2006CARS}.

The calculated configuration follows the pulse arrangement analyzed by Niu and Lee~\cite{Niu2012CARS}.
The pump and Stokes pulse centers coincide, and probe delays of 200, 500, 700, and 1000~fs have been considered.
The pump--Stokes separation is \icm{1555.35}, selected to probe the calculated vibrational structure.
Unlike the separable displaced-oscillator treatment used by Niu and Lee, the present model is derived from electronic-structure calculations and retains all modes in internal coordinates, with full Duschinsky mixing and HT contributions.

\begin{figure}[htbp]
\centering
\includegraphics[width=\linewidth]{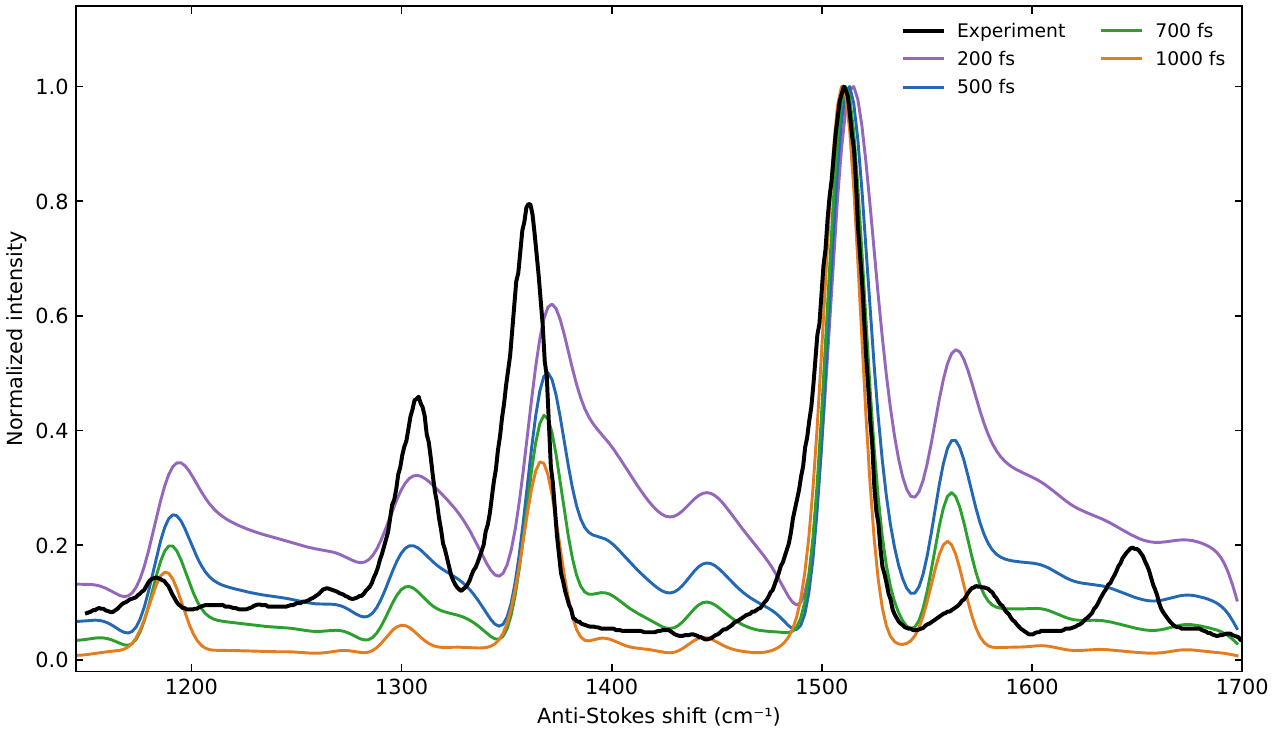}
\caption{R6G fs/ps CARS calculated with full Duschinsky mixing and linear HT contributions at probe delays of 200, 500, 700, and 1000 fs.
The pump--Stokes separation is \icm{1555.35}.
The experimental reference~\cite{Prince2006CARS}, digitized from Ref.~\citenum{Niu2012CARS}, is shown in black.
Calculated intensities are convolved with a Gaussian broadening function of width \icm{14} before the Raman-shift axes are scaled by 0.97.}
\label{fig:r6g_cars_full_mixing}
\end{figure}

\Fig{\ref{fig:r6g_cars_full_mixing}} compares the calculated spectra at these probe delays with the experimental spectrum of Prince and co-workers~\cite{Prince2006CARS}, digitized from \Fig{8(c)} of Ref.~\citenum{Niu2012CARS}.
The dominant band near \icm{1510}, which corresponds to an in-plane xanthene C--C stretching mode (\FigSI{5}), remains the most intense band for any value of the probe delays and was used as reference for the normalization.

At small delays, the band-shape is poorly resolved, with broad bands overall.
With increasing delay, the bands are more distinguishable but their relative intensities compared to the highest peak diminish.
Except for the band at \icm{1650}, absent in computations, the positions of all experimental peaks are predicted.
At a delay of 1000~fs, the relative intensity of the band at \icm{1180} is well reproduced, but that of the band near \icm{1570} is overestimated, while those at 1310 and \icm{1360} are clearly underestimated, with the first peak barely visible in the computed band-shapes.

On such complex process, several factors could explain the difference between experiment and theory.
The simulations describe wave-packet evolution on harmonic potential energy surfaces and accounts for electronic dephasing and population decay, but neglect vibrational dephasing within each electronic state.
In their analysis of CARS of R6G, Niu and Lee~\cite{Niu2012CARS} used a vibrational coherence lifetime of 500~fs, comparable to the probe delays used here.
Differences in vibrational dephasing rates could therefore contribute to the discrepancies in relative band intensities.
Other possible sources of discrepancies are the anharmonicity of the potential energy surfaces and the accuracy of the underlying electronic-structure calculations.
The choice of pulse parameters may also affect the predicted band shapes. 
However, identifying appropriate simulation parameters is not straightforward, given their sensitivity to the underlying electronic-structure calculations and the choice of damping factors.
In lack of extensive literature on the simulation of CARS spectra, a comprehensive study would be needed to devise a physically meaningful protocol, well beyond the current work.
However, thanks to this new tool, such analysis could be done routinely, paving the way to cost-effective prediction and interpretation of experimental data.

\subsubsection{Stimulated Raman scattering}
\label{sec:r6g_srs_results}

\begin{figure}[htbp]
\centering
\includegraphics[width=\linewidth]{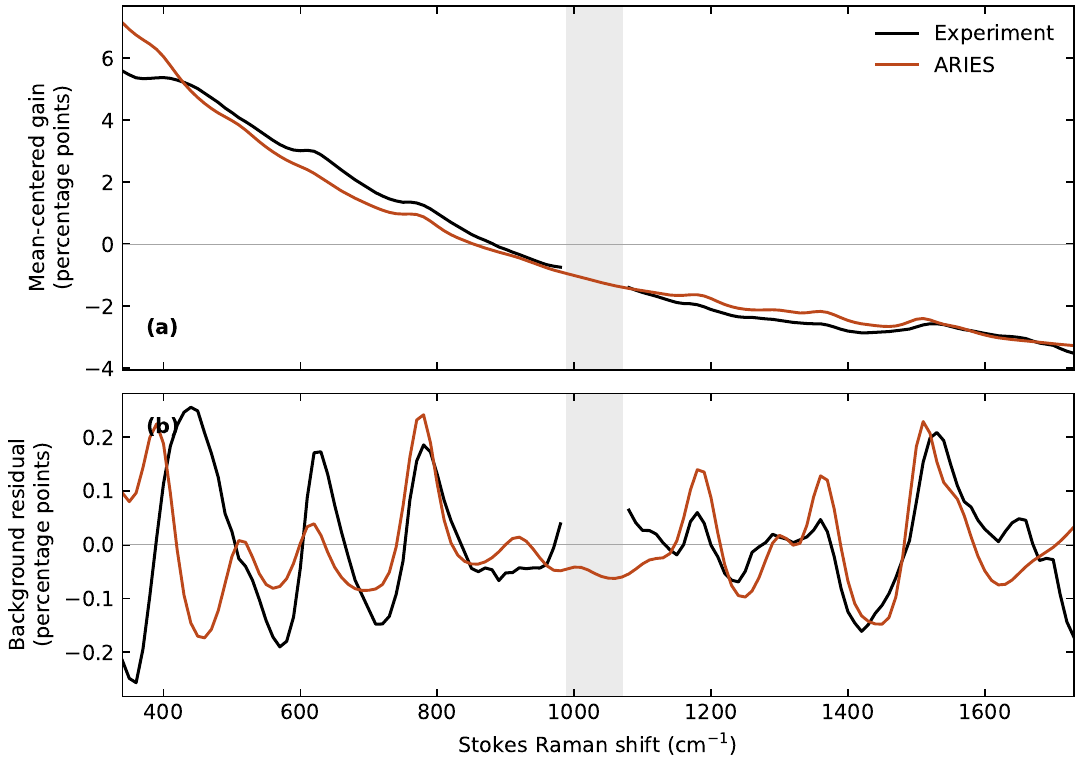}
\caption{Full-mixing FCHT Stokes SRS spectrum compared with the experiment at 540 nm and probe delay of 400 fs.~\cite{Frontiera2008FSRS}
(a) Mean-centered gain. (b) Background-subtracted spectra.
The shaded methanol region is excluded from the fit.
The calculated Raman-shift axis is multiplied by 0.97.}
\label{fig:r6g_srs_frontiera}
\end{figure}

\Fig{\ref{fig:r6g_srs_frontiera}} compares the calculated Stokes SRS spectrum with the experimental spectrum measured at 540 nm and a probe delay of 400 fs by Frontiera and co-workers~\cite{Frontiera2008FSRS}.
The signal is calculated from the interference between the third-order generated field and the transmitted probe, with all eight chronological histories summed coherently.
As before, all vibrational modes are retained, and the simulations account for Duschinsky mixing and HT contributions.
Based on experimental data, the calculated pump wavelength was set to 474.63~nm, corresponding to a detuning of \icm{-331.5} from the calculated 0--0 origin.

The calculated response contains a smooth electronic background with vibrational features superimposed.
Panel (a) compares the full traces after removal of their constant offsets and scaling of the calculated gain to the experiment.
Panel (b) isolates the band structure using the same smooth-background subtraction for both spectra and the same gain scale as in panel (a).
The experimental band near \icm{1033}, due to the solvent,\cite{Frontiera2008FSRS} is excluded from the fit.

The results from this simple simulation, with experimental pulse information directly used with no specific corrections are already promising.
Overall, the calculation reproduces the broad profile of the measured gain at a probe delay of 400~fs. 
After subtraction of the smooth background, the agreement is the clearest for the positive bands near \icm{780} and \icm{1520}. The bands near \icm{1180} and \icm{1360} are also present in both spectra, although their intensities are overestimated by the calculations.

The agreement is poorer at low Raman shifts. 
Near \icm{440}, the calculated and measured features have opposite signs, while the measured band near \icm{630} is considerably stronger than the calculated feature in this region. 
A further discrepancy occurs near \icm{1650}, where the calculation predicts a negative feature and the experimental residual is weakly positive. 

At this delay, the probe overlaps the edge of the Raman pump, which limits the time over which the vibrational coherence contributes to the gain. 
The calculations include optical coherence damping and electronic population loss but vibrational dephasing within each electronic state could further affect the band shapes and relative intensities.

\subsubsection{Two-dimensional electronic spectroscopy}
\label{sec:r6g_2des_results}

\begin{figure}[htbp]
\centering
\includegraphics[width=\linewidth]{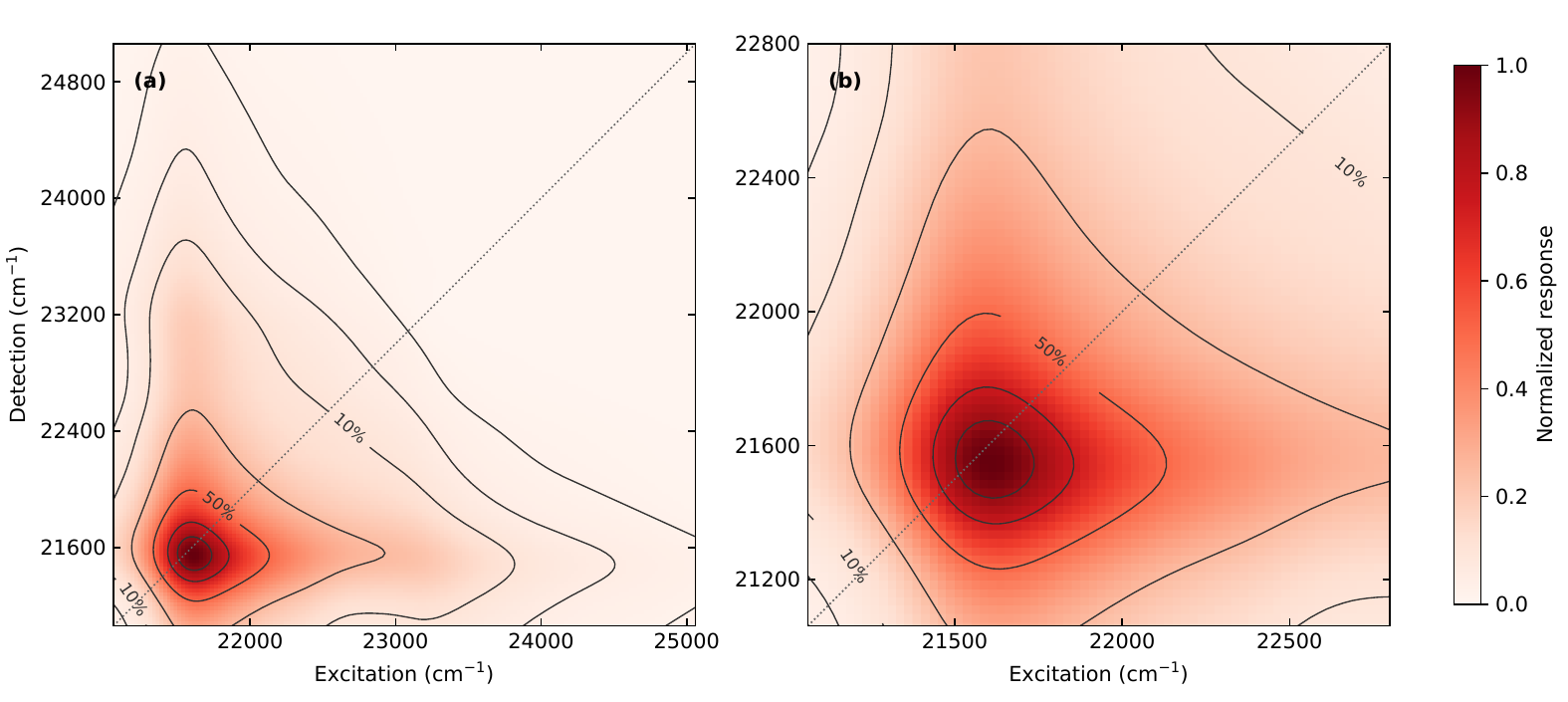}
\caption{Absorptive 2DES at a waiting time of 10 fs: (a) near-origin region and (b) closer view. The full-mixing FCHT model uses Gaussian broadening with a HWHM of \icm{100} on both coordinates. 
Both panels show the positive response normalized to the  full-map maximum. Positive contours are at 2, 5, 10, 25, 50, 75, and 90\%. 
The dotted line denotes equal excitation and detection frequencies.}
\label{fig:r6g_2des}
\end{figure}

Finally, \Fig{\ref{fig:r6g_2des}} shows the absorptive R6G response with a waiting time of 10 fs.
The near-origin region in panel (a) is dominated by a peak close to the diagonal, with its sampled maximum near \icm{21611} on the excitation axis and \icm{21561} on the detection axis.
The closer view in panel (b) reveals its asymmetric profile, while the lower-intensity contours in panel (a) extend towards higher frequencies along both axes.

The model includes one excited electronic surface and therefore contains ground-state bleaching (GSB) and stimulated emission (SE), but no excited-state absorption (ESA).
While ARIES can also describe ESA, in which an electronically excited molecule absorbs a photon and reaches a higher electronic state, the prediction of such process faces additional difficulties for the electronic structure calculations.
Indeed, besides requiring the prediction of potential-energy surfaces for the higher states, which can be readily done with standard TD-DFT implementation, the prediction of ESA also involves transition dipole moments between excited states and, for HT contributions, their derivatives with respect to nuclear coordinates.
These properties are not routinely available from standard electronic-structure calculations, complicating the full prediction of 2DES and increasing its overall cost compared to the other techniques considered in this work.

\subsubsection{Computational cost}
\label{sec:r6g_cost}

Table~\ref{tab:r6g_wall_times} gives representative ARIES wall times for the 186-mode R6G calculations measured on a system equipped with two AMD EPYC 7542 processors at 2.5 GHz. 

\begin{table}[htbp]
 \centering
 \caption{Measured wall times for the R6G spectroscopic calculations, starting from prepared electronic-structure data, measured on a system equipped with two AMD EPYC 7542 processors at 2.5 GHz.}
 \label{tab:r6g_wall_times}
 \begin{tabular}{@{}lr@{}}
  \toprule
  Response  & Wall time \\
  \midrule
  OPA, internal coordinates & 23 s \\
  RR, projected amplitudes & 10 min 49 s \\
  RR, two-observation spectrum & 15 min 54 s \\
  2DES, rephasing and nonrephasing & 3 min 51 s \\
  SRS & 2 h 01 min \\
  CARS, multiple probe delays & 7 h 11 min \\
  \bottomrule
 \end{tabular}
\end{table}

The computational cost depends on the number of interactions, the number of contributing pathways, and the quadrature needed to integrate over the field-interaction times. 
For finite pulses, these times are sampled over the pulse envelopes, whereas in the impulsive 2DES calculation they are fixed, reducing the number of molecular kernel evaluations. 
Moreover, as shown in Eq.~\eqref{eq:kernel_weight_decomposition}, pulse delays, laser detunings, and electronic damping enter the temporal weights and the same molecular kernel can be used for these different settings. 
For R6G, this allowed the different CARS delay spectra to be obtained from one molecular kernel evaluation.

\section{Conclusions}
\label{sec:conclusions}

We have presented a unified time-dependent framework for the simulation of linear and nonlinear vibronic spectra within the harmonic approximation. The formulation describes transition amplitudes, optical response functions, and multitime molecular correlations using a common representation of the molecular dynamics. By separating molecular propagation from the experimental fields and detection conditions, different spectroscopic techniques can be treated without deriving and implementing a separate molecular response for each experiment. The nuclear contributions are evaluated analytically through Gaussian generating functions, accounting for changes in vibrational frequencies, equilibrium displacements, Duschinsky mixing, and Herzberg–Teller effects without explicit summation over intermediate vibrational states.

Comparisons with UFSS for OPA, CARS, SRS, and 2DES show agreement at relative errors of approximately \(10^{-6}\) or smaller under both impulsive or finite Gaussian excitation. The equivalence between projected Raman amplitudes and the corresponding two-observation correlation was also verified, demonstrating that state-resolved and full-spectrum descriptions can be obtained from the same underlying molecular formulation.

The applicability to realistic molecular systems was illustrated using rhodamine 6G, for which OPA, RR, CARS, SRS, and 2DES were simulated from a common harmonic description retaining all 186 vibrational modes, Duschinsky mixing, and linear Herzberg–Teller contributions. 
The separation of the molecular and experimental contribution allowed the four CARS probe delays to be treated with a single evaluation of the molecular kernel.
The same strategy was used to vary the damping of in the SRS calculation.

The framework has been implemented in ARIES and validated against independent calculations. 
Beyond its theoretical generality, ARIES provides a straightforward way to set up different spectroscopic calculations. The user only needs to supply the molecular data obtained from standard electronic-structure calculations, define the sequence of light–matter interactions and their experimental conditions, and select the desired acquisition. ARIES automatically generates the contributing molecular pathways and evaluates the corresponding spectroscopic response, without requiring spectroscopy-specific derivations or implementations.

Although the accuracy of the resulting spectra remains dependent on the underlying static picture and harmonic-oscillator approximation, as well as obviously the level of electronic structure calculation, the proposed framework offers a flexible and accessible computational tool for investigating vibronic effects across a broad range of linear and nonlinear spectroscopies.

A natural extension of the present treatment would be to account for the loss of vibrational coherence during the propagation.
This would make it possible to investigate how vibrational lifetimes govern the time evolution of the CARS signal and the changes in SRS band shapes with pump--probe delay.

\appendix
\section{Gaussian determinant and phase convention}
\label{app:gaussian_determinant}

The matrix $\boldsymbol A=\boldsymbol A^{\mathsf T}$ in Eq.~\eqref{eq:generating_function} is accretive. 
The ket and bra propagators contribute purely imaginary symmetric quadratic matrices. 
Its Hermitian part therefore comes entirely from the Gaussian boundary. 
For harmonic eigenstate boundaries, the quadratic envelope on each boundary coordinate has matrix $\boldsymbol G=\boldsymbol J^{\mathsf T}\boldsymbol \Omega \boldsymbol J\succ0$.
Adding the boundary matrix into the integration coordinates gives
\begin{equation}
 \boldsymbol A=\boldsymbol R+\mathrm i\boldsymbol S,\qquad
 \boldsymbol R=\frac{\boldsymbol A+ \boldsymbol A^\dagger}{2}\succeq0,\qquad
 \operatorname{Re}(z^\dagger \boldsymbol Az)=z^\dagger \boldsymbol R z\ge0.
 \label{eq:appendix_accretive_matrix}
\end{equation}

Schur elimination preserves accretivity and starts at the Gaussian boundaries.
The nonsingular propagator couplings ensure that the Hermitian part of each pivot block remains positive definite so the scalar pivots $d_j$ obtained by Shur decomposition  have positive real parts. 
The Gaussian determinant factor is obtained by taking their principal inverse square roots and multiplying,
\begin{equation}
 (\det \boldsymbol A)_{\mathrm G}^{-1/2}
 =\prod_j d_j^{-1/2}
 =\exp\!\left[-\frac12\sum_j\operatorname{log}d_j\right].
 \label{eq:appendix_pivot_trace_log}
\end{equation}
This selects the branch continuously connected to the real positive-definite Gaussian integral while taking the principal scalar square root of the assembled determinant does not guarantee it. 

\section*{Data Availability Statement}
The input files, Gaussian formatted checkpoint files for rhodamine 6G, calculated spectra, and scripts used for the numerical validation and preparation of the figures are available on Zenodo (\texttt{https://doi.org/10.5281/zenodo.25601821}).
The ARIES source code is available on GitHub (\url{https://github.com/bianchea/aries}) and is archived on Zenodo (\texttt{https://doi.org/10.5281/zenodo.20312217}).

\begin{suppinfo}
Supporting data for the numerical convergence tests of UFSS and ARIES (Tables~S1--S5) and additional results for rhodamine 6G are available.
The latter include the superposition of optimized ground- and excited-state geometries, Duschinsky matrices, shift vectors, and Huang--Rhys factors in Cartesian and internal coordinates.
Results illustrating the effect of excluding the lowest-frequency mode on the OPA spectrum and the atomic displacements along ground-state normal mode~146 are also provided (Figures~S1--S5).
\end{suppinfo}

\bibliography{refs,papers_JB}

\begin{tocentry}
\centering
\includegraphics[]{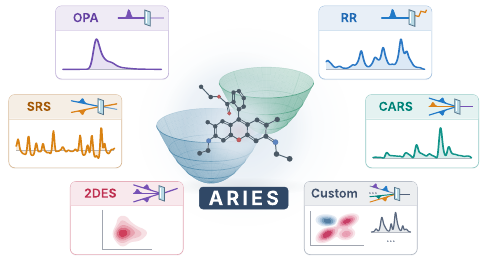}
\end{tocentry}

\end{document}


\clearpage
\section{Numerical validation}
In the UFSS calculations, the vibrational basis retains oscillator states satisfying $\sum_i n_i\omega_i \leq c\,\omega_{\min}$, where $n_i$ is the occupation of basis mode $i$ and $\omega_{\min}$ is the lowest basis-mode frequency.
Each Gaussian pulse is sampled at $N_p$ equally spaced points within $\pm 10\sigma$ of its center, where $\sigma$ is the standard deviation of the field envelope. 
The detection FFT grid has a time step of at most $\Delta t$ (in atomic units) and a positive-time half-window of at least $L/\gamma$, where $\gamma$ is the damping rate. 

\begin{table}[htbp]
\centering
\caption{UFSS convergence for OPA with Gaussian pulses. Each pair refines the indicated numerical parameter.}
\label{tab:si_opa_gaussian}
\fontsize{9}{11}\selectfont
\setlength{\tabcolsep}{3pt}
\begin{tabular}{lllrrr}
\toprule
Response & Parameter & Value & $\mathrm{Re}\,R$ & $\mathrm{Im}\,R$ & $\epsilon_{RMSE}$ \\
\midrule
OPA & $c$ & 12 & -1.35416560367e+02 & 6.92182893625e+02 & -- \\
 &  & 14 & -1.35416559051e+02 & 6.92182890942e+02 & 3.40e-08 \\
\addlinespace[2pt]
OPA & $N_p$ & 6145 & -1.35416560361e+02 & 6.92182893624e+02 & -- \\
 &  & 12289 & -1.35416560361e+02 & 6.92182893623e+02 & 7.02e-12 \\
\addlinespace[2pt]
OPA & $\Delta t$ & 0.5 & -1.35416560367e+02 & 6.92182893625e+02 & -- \\
 &  & 0.25 & -1.35416560365e+02 & 6.92182893615e+02 & 1.43e-11 \\
\addlinespace[2pt]
OPA & $L$ & 40 & -1.35416560365e+02 & 6.92182893615e+02 & -- \\
 &  & 80 & -1.35416560370e+02 & 6.92182893636e+02 & 3.04e-11 \\
\addlinespace[2pt]
\bottomrule
\end{tabular}
\end{table}
\begin{table}[htbp]
\centering
\caption{UFSS convergence for CARS with Gaussian pulses. Each pair refines the indicated numerical parameter.}
\label{tab:si_cars_gaussian}
\fontsize{9}{11}\selectfont
\setlength{\tabcolsep}{3pt}
\begin{tabular}{lllrrr}
\toprule
Response & Parameter & Value & $\mathrm{Re}\,R$ & $\mathrm{Im}\,R$ & $\epsilon_{RMSE}$ \\
\midrule
CARS & $c$ & 14 & 1.06830264018e+01 & -4.32989933346e+02 & -- \\
 &  & 16 & 1.06830267418e+01 & -4.32989932754e+02 & 1.08e-08 \\
\addlinespace[2pt]
CARS & $N_p$ & 6145 & 1.06830025162e+01 & -4.32989095971e+02 & -- \\
 &  & 12289 & 1.06829960600e+01 & -4.32988847161e+02 & 5.75e-07 \\
\addlinespace[2pt]
CARS & $\Delta t$ & 0.5 & 1.06831283112e+01 & -4.32993922411e+02 & -- \\
 &  & 0.25 & 1.06831283020e+01 & -4.32993922128e+02 & 2.07e-09 \\
\addlinespace[2pt]
CARS & $L$ & 40 & 1.06831283020e+01 & -4.32993922128e+02 & -- \\
 &  & 80 & 1.06831283024e+01 & -4.32993922141e+02 & 3.04e-11 \\
\addlinespace[2pt]
\bottomrule
\end{tabular}
\end{table}
\begin{table}[htbp]
\centering
\caption{UFSS convergence for SRS with Gaussian pulses. Each pair refines the indicated numerical parameter.}
\label{tab:si_srs_gaussian}
\fontsize{9}{11}\selectfont
\setlength{\tabcolsep}{3pt}
\begin{tabular}{lllrrr}
\toprule
Response & Parameter & Value & $\mathrm{Re}\,R$ & $\mathrm{Im}\,R$ & $\epsilon_{RMSE}$ \\
\midrule
SRS & $c$ & 14 & 1.13867716144e+02 & 0.00000000000e+00 & -- \\
 &  & 16 & 1.13867715979e+02 & 0.00000000000e+00 & 1.15e-08 \\
\addlinespace[2pt]
SRS & $N_p$ & 6145 & 1.13867539578e+02 & 0.00000000000e+00 & -- \\
 &  & 12289 & 1.13867480900e+02 & 0.00000000000e+00 & 5.16e-07 \\
\addlinespace[2pt]
SRS & $\Delta t$ & 0.5 & 1.13868656172e+02 & 0.00000000000e+00 & -- \\
 &  & 0.25 & 1.13868656887e+02 & 0.00000000000e+00 & 2.76e-08 \\
\addlinespace[2pt]
SRS & $L$ & 40 & 1.13868656887e+02 & 0.00000000000e+00 & -- \\
 &  & 80 & 1.13868656887e+02 & 0.00000000000e+00 & 3.37e-16 \\
\addlinespace[2pt]
\bottomrule
\end{tabular}
\end{table}
\begin{table}[htbp]
\centering
\caption{UFSS vibrational basis convergence with impulsive fields.}
\label{tab:si_impulsive_basis}
\fontsize{9}{11}\selectfont
\setlength{\tabcolsep}{3pt}
\begin{tabular}{lllrrr}
\toprule
Response & Parameter & Value & $\mathrm{Re}\,R$ & $\mathrm{Im}\,R$ & $\epsilon_{RMSE}$ \\
\midrule
OPA & $c$ & 16 & -1.08046843360e+02 & 5.52282059718e+02 & -- \\
 &  & 18 & -1.08046843359e+02 & 5.52282059717e+02 & 4.16e-11 \\
\addlinespace[2pt]
CARS & $c$ & 16 & -2.28289141665e+02 & 1.46911549379e+02 & -- \\
 &  & 18 & -2.28289225767e+02 & 1.46911534419e+02 & 8.22e-07 \\
\addlinespace[2pt]
SRS & $c$ & 16 & 5.42163395095e+01 & 0.00000000000e+00 & -- \\
 &  & 18 & 5.42163322566e+01 & 0.00000000000e+00 & 7.38e-07 \\
\addlinespace[2pt]
2DES, R & $c$ & 16 & -5.15247097678e+01 & -2.69319646768e+02 & -- \\
 &  & 18 & -5.15246257896e+01 & -2.69319630422e+02 & 6.84e-07 \\
\addlinespace[2pt]
2DES, NR & $c$ & 16 & 3.03659623380e+01 & -2.72517478675e+02 & -- \\
 &  & 18 & 3.03660377349e+01 & -2.72517438241e+02 & 8.29e-07 \\
\addlinespace[2pt]
\bottomrule
\end{tabular}
\end{table}
\begin{table}[htbp]
\centering
\caption{ARIES integration convergence. $N_{\mathrm{tot}}$ is the total number of molecular integrand evaluations, summed over all contributing histories and sampled delays. I and G denote impulsive and Gaussian fields while R and NR denote rephasing and nonrephasing 2DES.}
\label{tab:si_aries_quadrature}
\fontsize{9}{11}\selectfont
\setlength{\tabcolsep}{3pt}
\begin{tabular}{lrrrr}
\toprule
 Response & $N_{\mathrm{tot}}$ & $\mathrm{Re}\,R$ & $\mathrm{Im}\,R$ & $\epsilon_{RMSE}$ \\
\midrule
 OPA (I) & 298 & -1.08046802459e+02 & 5.52282061316e+02 & -- \\
 & 342 & -1.08046763297e+02 & 5.52282044111e+02 & 6.08e-07 \\
\addlinespace[2pt]
OPA (G) & 298 & -1.35416585014e+02 & 6.92182915232e+02 & -- \\
 & 342 & -1.35416535932e+02 & 6.92182893668e+02 & 6.08e-07 \\
\addlinespace[2pt]
CARS (I) & 676 & -2.28289259667e+02 & 1.46911534543e+02 & -- \\
 & 802 & -2.28289255070e+02 & 1.46911540569e+02 & 2.79e-07 \\
\addlinespace[2pt]
CARS (G) & 2207744 & 1.06829979907e+01 & -4.32988773054e+02 & -- \\
 & 2546432 & 1.06829962796e+01 & -4.32988764338e+02 & 2.24e-07 \\
\addlinespace[2pt]
SRS (I) & 1136 & 5.42163349201e+01 & 0.00000000000e+00 & -- \\
 & 1368 & 5.42163322672e+01 & 0.00000000000e+00 & 9.53e-07 \\
\addlinespace[2pt]
SRS (G) & 2207744 & 1.13867464257e+02 & 0.00000000000e+00 & -- \\
 & 2546432 & 1.13867462062e+02 & 0.00000000000e+00 & 1.88e-07 \\
\addlinespace[2pt]
2DES, R (I) & 2736 & -5.15246010523e+01 & -2.69319636794e+02 & -- \\
 & 3250 & -5.15245918154e+01 & -2.69319634291e+02 & 3.40e-07 \\
\addlinespace[2pt]
2DES, NR (I) & 2710 & 3.03660632505e+01 & -2.72517437019e+02 & -- \\
 & 3188 & 3.03660713350e+01 & -2.72517431897e+02 & 3.43e-07 \\

\addlinespace[2pt]
\bottomrule
\end{tabular}
\end{table}
\clearpage

\section{Rhodamine 6G}

\begin{figure}[htbp]
  \centering
  \includegraphics[width=0.9\linewidth]{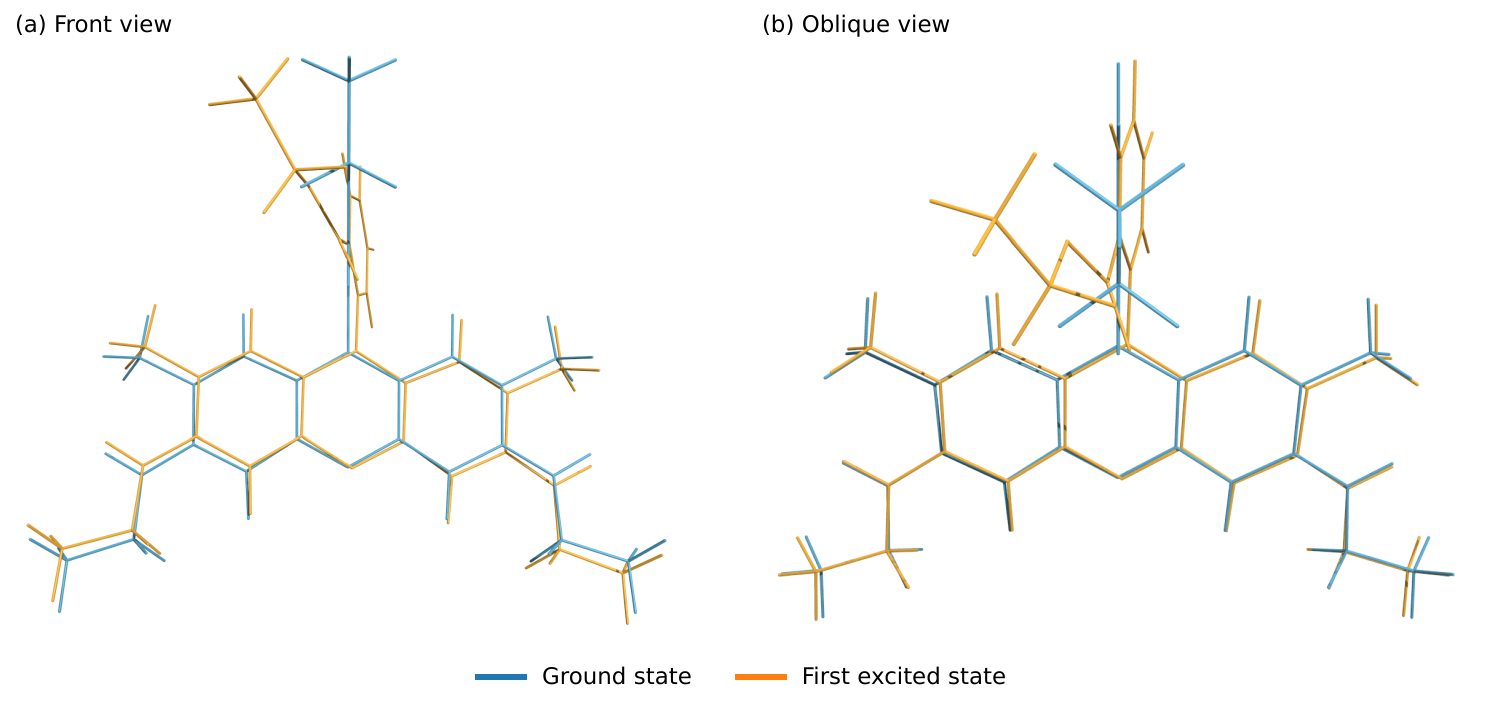}
  \caption{Aligned rhodamine 6G ground-state (blue) and resonant excited-state
  (orange) geometries: (a) front and (b) oblique views.}
  \label{fig:r6g_geometry_overlap_si}
\end{figure}

\begin{figure}[htbp]
  \centering
  \includegraphics[width=\linewidth]{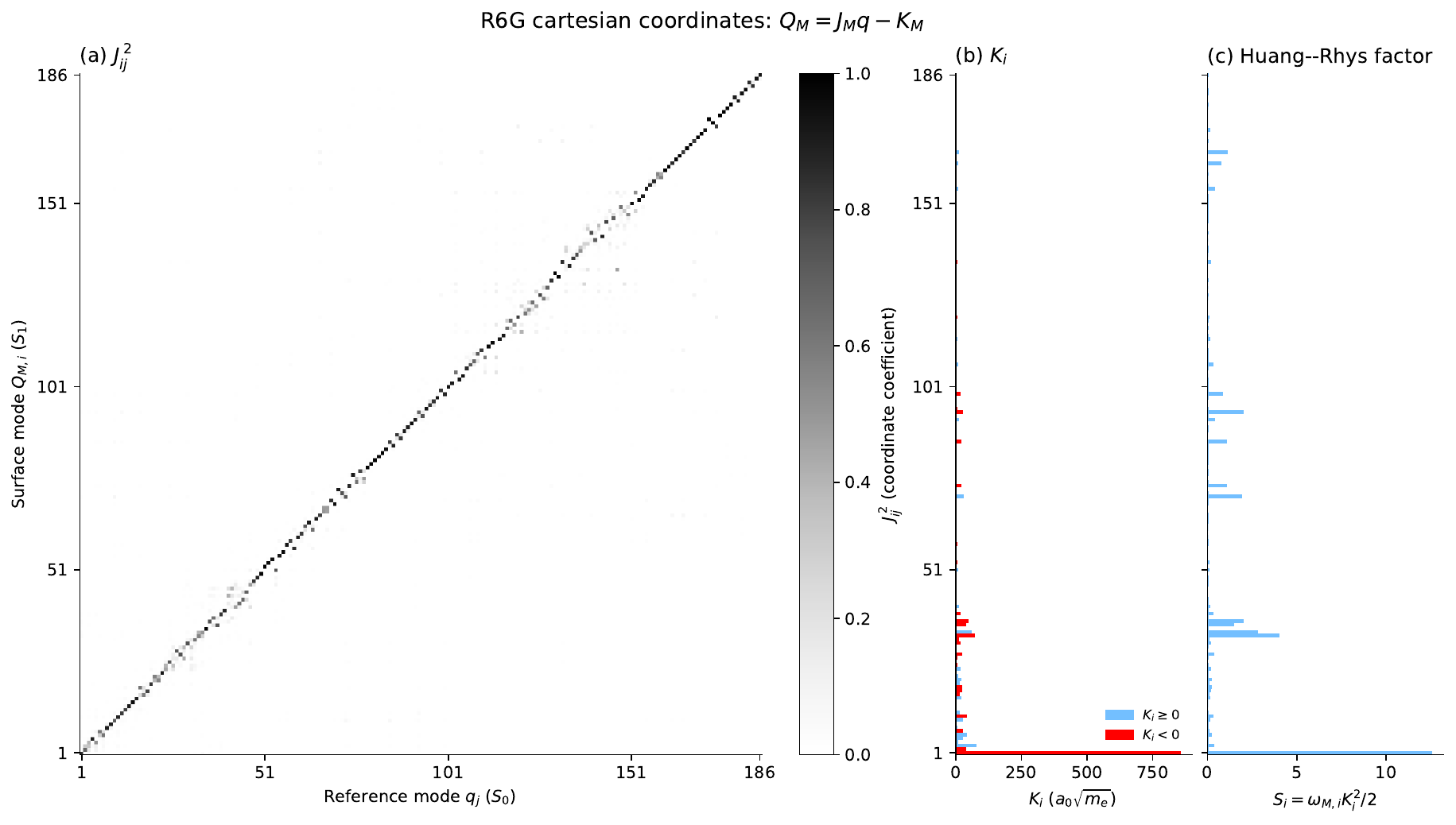}
  \caption{Rhodamine 6G Duschinsky matrix $J_{S_1}$ (a), shift vector $K_{S_1}$
  (b), and Huang--Rhys factors for each mode
  $S_i=\omega_{S_1,i}K_{S_1,i}^2/2$ (c), in Cartesian coordinates.}
  \label{fig:r6g_cartesian_jk_si}
\end{figure}

\begin{figure}[htbp]
  \centering
  \includegraphics[width=\linewidth]{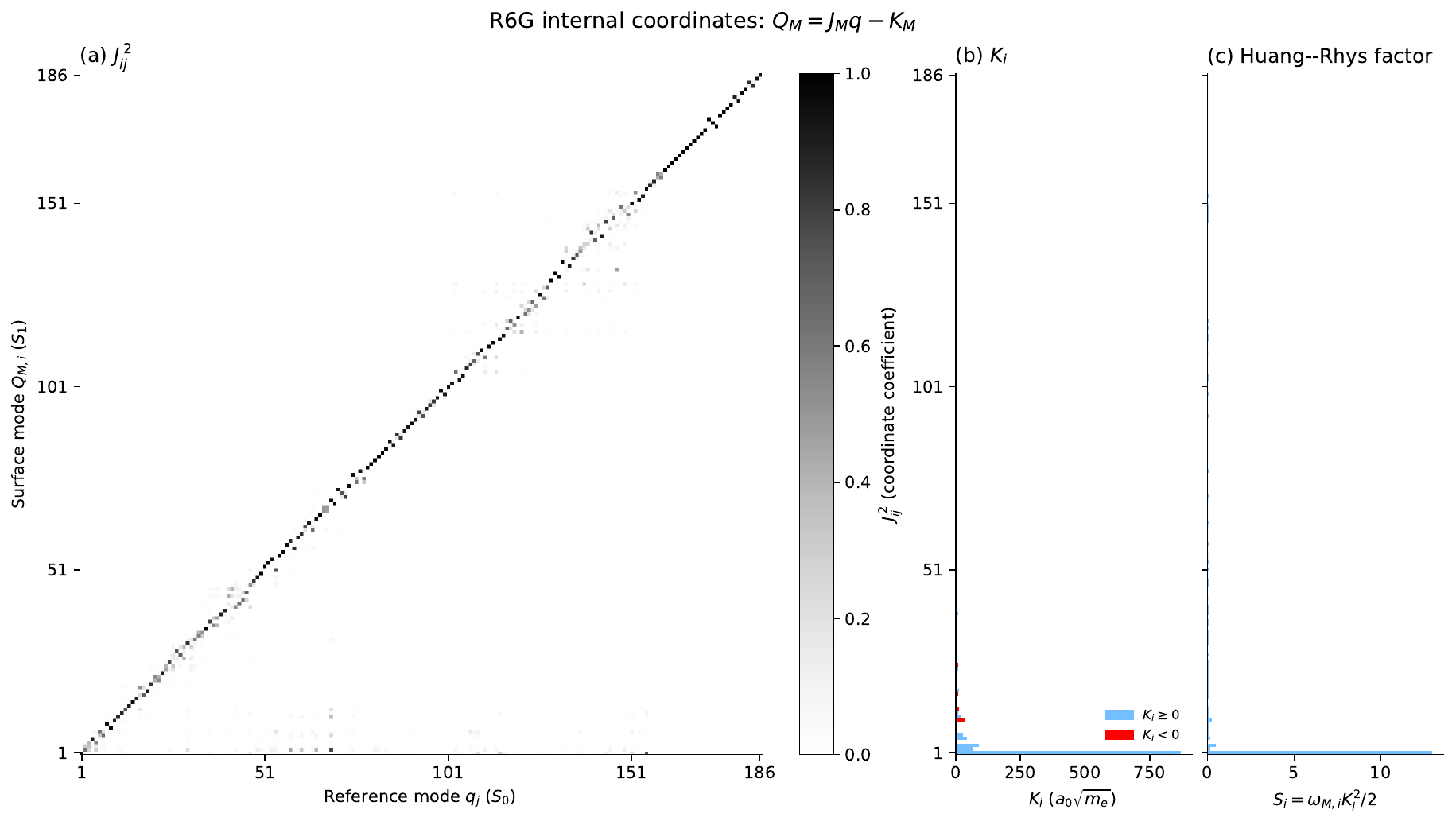}
  \caption{Rhodamine 6G Duschinsky matrix $J_{S_1}$ (a), shift vector $K_{S_1}$
  (b), and Huang--Rhys factors for each mode
  $S_i=\omega_{S_1,i}K_{S_1,i}^2/2$ (c), in internal coordinates.}
  \label{fig:r6g_internal_jk_si}
\end{figure}

\begin{figure}[htbp]
  \centering
  \includegraphics[width=\linewidth]{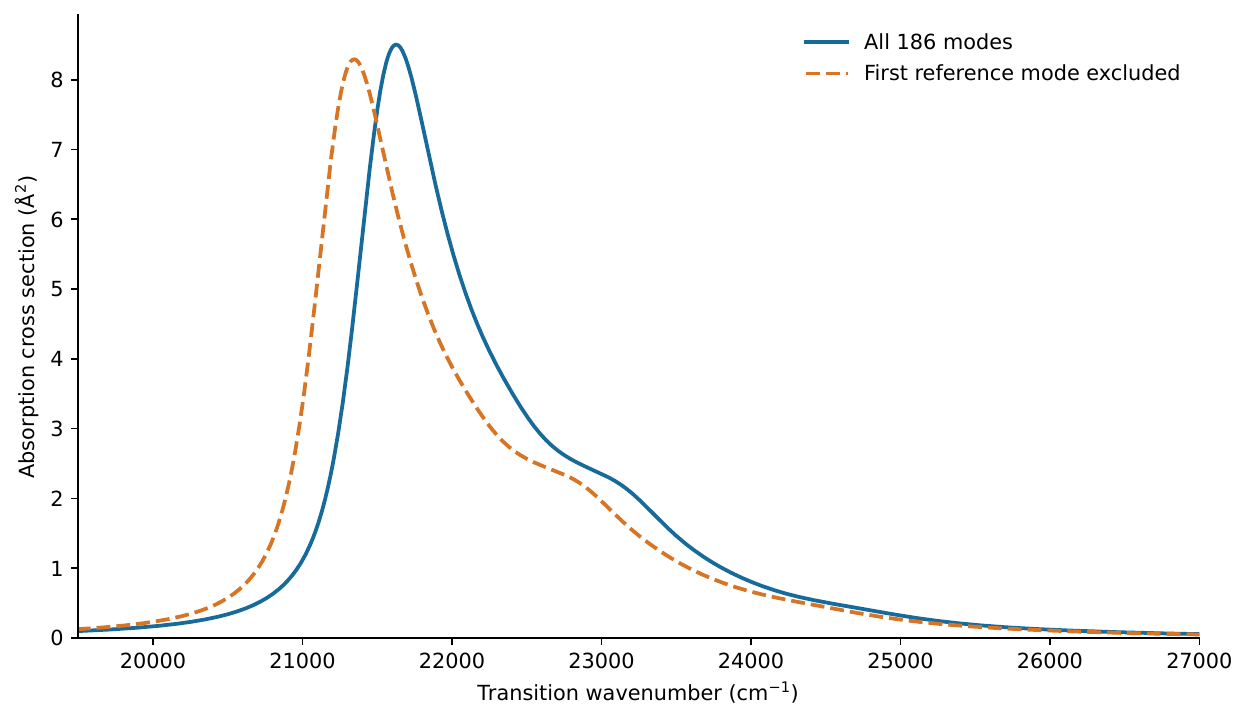}
  \caption{Internal-coordinate R6G OPA spectra for the full model (solid)
  and with the first reference normal mode excluded (dashed).
  Gaussian broadening with a half-width at half-maximum of 135~cm$^{-1}$ is applied.}
  \label{fig:r6g_opa_mode1_si}
\end{figure}

\begin{figure}[htbp]
  \centering
  \includegraphics[width=0.69\linewidth]{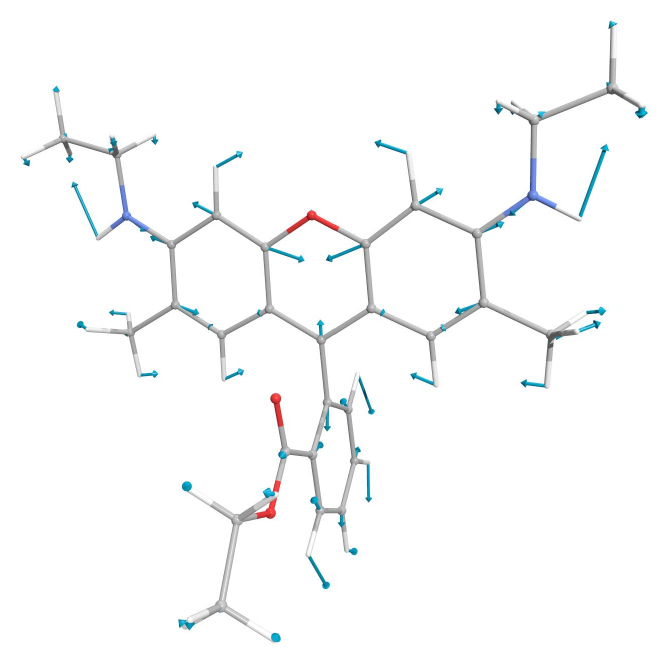}
  \caption{Ground-state normal mode 146 of rhodamine 6G. Arrows show atomic displacements, enlarged for visibility.}
  \label{fig:r6g_cars_mode_si}
\end{figure}